\documentclass[
 reprint,
 amsmath,amssymb,
 aps,
 pra,
 nofootinbib,
 preprintnumbers,
 superscriptaddress
]{revtex4-2}

\usepackage{graphicx}

\begin{document}

\preprint{FERMILAB-PUB-26-0908-ETD-STUDENT}
\title{Hardware-Efficient Recurrent Neural Decoders for Surface Codes: Toward Real-Time FPGA Deployment}

\author{Karrie~Kah~Yee~Chey}
\affiliation{Fermi National Accelerator Laboratory, Batavia, IL 60510, USA}
\affiliation{School of Computing, DePaul University, Chicago, IL 60604, USA}

\author{Giuseppe~Di~Guglielmo}
\affiliation{Fermi National Accelerator Laboratory, Batavia, IL 60510, USA}

\author{Vince~Kurtz}
\affiliation{School of Computing, DePaul University, Chicago, IL 60604, USA}

\author{Andy~C.~Y.~Li}
\affiliation{Fermi National Accelerator Laboratory, Batavia, IL 60510, USA}

\author{Gabriel~N.~Perdue}
\affiliation{Fermi National Accelerator Laboratory, Batavia, IL 60510, USA}

\date{\today}

\begin{abstract}
Real-time surface-code quantum error correction requires
accurate decoders that operate within the resource and
timing constraints of classical hardware.
There may be scaling advantages to running decoding algorithms on edge hardware, with the possibility of co-locating in the cryogenics offering even further savings.
This motivates studies of efficient decoders that may be translated to hardware.
We study neural-network decoders based on gated recurrent
units (GRUs) for rotated surface codes at distances
$d=5,7,9$ under simulated circuit-level noise.
Across the tested physical error rates of $0.3\%$,
$0.4\%$, and $0.5\%$, single-basis $Z$-memory GRU
decoders reduce logical error probabilities by
14.3--41.8\% relative to uncorrelated minimum-weight
perfect matching (MWPM).
At $p=0.4\%$, sharing recurrent layers between $X$-
and $Z$-memory decoders reduces the total parameter
count by 31--50\% while retaining an advantage over
uncorrelated MWPM in both bases.
Distilled student models achieve 3.68-fold and 3.31-fold
parameter reductions at $d=5$ and $d=7$, respectively,
while retaining a decoding advantage over uncorrelated
MWPM after quantization.
Mixed-precision quantization preserves the performance
of the full teacher at $d=9$, with no statistically
detectable degradation on the evaluated samples.
Correlated MWPM achieves lower logical error probabilities
than all evaluated floating-point GRU decoders at $d=7$
and $9$, and lower observed logical error probabilities
than the quantized decoders at all three distances
for $p=0.4\%$.
FPGA synthesis shows that reducing numerical precision
can shift resource usage from digital signal processing
(DSP) blocks to lookup tables (LUTs) with comparable
inference latency.
At $d=5$, the estimated initiation interval of
5.44~$\mu$s at 200~MHz is shorter than the nominal
shot duration of 5.5~$\mu$s.
These findings demonstrate the complementary roles
of architectural and numerical compression and motivate
the joint optimization of decoding accuracy, model
complexity, and hardware efficiency for scalable
quantum error correction.
\end{abstract}

\maketitle

\section{Introduction}
\label{sec:introduction}

Quantum error correction (QEC) enables reliable
quantum computation by encoding logical information
across multiple physical qubits and repeatedly
measuring stabilizers to detect errors without
collapsing the encoded quantum state.
Among the proposed QEC schemes, the surface code
is particularly promising because of its locality
and relatively high error threshold
\cite{kitaev2003fault,dennis2002topological,fowler2012surface}.
Recent experimental demonstrations of logical error
suppression below the surface-code threshold
\cite{google2025below}
highlight the importance of developing classical
processing systems capable of supporting
fault-tolerant quantum computation at scale.
As quantum systems increase in size, classical
decoders must process an increasing volume of
syndrome information while satisfying the
throughput and latency requirements imposed by
quantum operations
\cite{battistel2023realtime}.

Minimum-weight perfect matching (MWPM) remains a
widely used approach to surface-code decoding
\cite{edmonds1965paths,fowler2012surface,
higgott2022pymatching,higgott2025sparse}.
Neural-network decoders offer an alternative by
learning statistical relationships between
syndrome information and logical errors directly
from training data
\cite{varsamopoulos2018decoding,baireuther2018machine,
gicev2023scalable,varbanov2025neural}.
Recent advances demonstrated high decoding
accuracy on experimental quantum processors
\cite{bausch2024learning}, as well as real-time
decoding on commercial computing accelerators
\cite{senior2025scalable}.
Dedicated hardware implementations using
field-programmable gate arrays (FPGAs) and
application-specific integrated circuits (ASICs)
provide further opportunities to address the
computational requirements of QEC
\cite{overwater2022neural,liyanage2023scalable,
barber2025realtime,wu2025micro},
with experimental demonstrations of FPGA-based
real-time quantum error correction
\cite{caune2024demonstrating,yang2026realtime}.

For neural decoders, however, translating decoding
accuracy into hardware efficiency requires
consideration of several interacting design choices.
The computational requirements of a neural decoder
are determined not only by the underlying quantum
error correction code, but also by how the
decoding function is represented and executed.
Networks with comparable parameter counts may
exhibit different decoding capabilities, while
reducing numerical precision does not necessarily
lead to proportional reductions in hardware
resource requirements or inference latency.
Knowledge distillation \cite{hinton2015distilling}
and quantization-aware training
\cite{jacob2018quantization,coelho2021automatic}
provide complementary mechanisms for reducing
computational requirements, but their effectiveness
depends on the characteristics of the network
architecture and its numerical representation.
Treating architectural design, numerical precision,
and hardware implementation as independent
optimization problems may therefore obscure
opportunities for more efficient decoding.

In this work, we investigate these interactions
using gated recurrent unit (GRU) decoders for
rotated surface codes at code distances
$d=5,7,9$ under simulated circuit-level
noise.
We examine how recurrent depth and hidden width influence decoding
performance, and investigate the trade-off
between decoding accuracy and parameter sharing
in joint $X/Z$ memory-basis decoders.
Knowledge distillation and fixed-point
quantization are subsequently used to explore
the complementary roles of architectural and
numerical compression.
Using hls4ml
\cite{duarte2018fast,fahim2021hls4ml,khoda2023},
we evaluate FPGA resource utilization and
estimated inference timing across different
numerical precisions, reuse factors, and
synthesis configurations.

Our results show that architectural compression
can retain a decoding advantage over uncorrelated
MWPM at smaller code distances, while numerical
compression provides an alternative at $d=9$,
where reducing model capacity compromises decoding
performance.
FPGA synthesis further demonstrates that numerical
precision provides an additional degree of freedom
for balancing digital signal processing (DSP) and lookup table (LUT) utilization while
maintaining comparable inference latency.
At $d=5$, the estimated initiation interval
indicates that the synthesized decoder can
potentially keep pace with the nominal shot
arrival rate.

\section{Background, Related Work, and Our Contributions}

\subsection{Surface-code QEC and syndrome measurements}

\begin{figure*}[t]
    \centering
    \includegraphics[width=\textwidth]{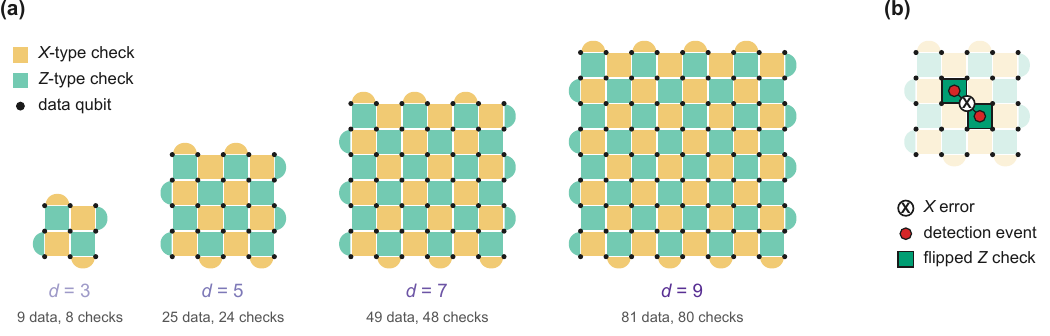}
    \caption{
    (a) Rotated surface-code layouts at $d=3,5,7,9$.
    Each code consists of $d^2$ data qubits (dots)
    and $d^2-1$ stabilizer checks, equally divided
    between $X$- and $Z$-type checks.
    The stabilizer checks act on four data qubits
    in the interior (squares) and two at the
    boundaries (half-disks).
    Each check is measured once per syndrome-extraction
    round using an associated ancilla qubit,
    not explicitly shown.
    (b) A single $X$ error on the central data qubit
    of the $d=5$ code produces two detection events
    at the adjacent $Z$-type checks in an otherwise
    error-free circuit.
    The adjacent $X$-type checks are unaffected.
    Both panels use the rotated surface-code geometry
    generated by Stim.
    }
    \label{fig:surface_code}
\end{figure*}

In this work, we evaluate the performance of the proposed neural decoder architecture on the surface code \cite{kitaev2003fault}, which is one of the best-studied QEC architectures and the standard against which new approaches are judged. 
Each surface code is governed by an accuracy threshold \cite{dennis2002topological}: below a critical error rate, encoded information can be protected arbitrarily well as the code grows.
Here we study the rotated surface code~\cite{bombin2007optimal} for significant qubit-count savings over the original layout. 
Figure~\ref{fig:surface_code} illustrates the
rotated surface-code layouts and how physical
errors give rise to detection events.
A canonical pedagogical introduction to the surface code can be found in Ref.~\cite{fowler2012surface}.
We use Stim \cite{gidney2021stim} as a fast stabilizer-circuit simulator to generate our training and test data.
Hardware demonstrations have shown a distance-5 code outperforming a distance-3 code~\cite{google2023suppressing} and distance-5 and distance-7 codes running memory experiments below threshold~\cite{google2025below}. 

\subsection{Minimum-weight perfect matching}


MWPM, based on
the blossom algorithm~\cite{edmonds1965paths},
is a widely used decoder for the surface
code~\cite{dennis2002topological}.
PyMatching~\cite{higgott2022pymatching} is an
open-source package for MWPM decoding.
Its implementation of the sparse blossom algorithm~\cite{higgott2025sparse}
provides an efficient exact MWPM solver.

Standard or uncorrelated MWPM assumes independent graphlike error
mechanisms, each producing at most two detection
events. However, a single physical fault can
introduce correlations between error mechanisms,
such as the $X$ and $Z$ components of a $Y$ error.
Support for correlated matching was introduced
in PyMatching v2.3.
The correlated decoder uses two matching passes,
with the errors inferred in the first pass used
to reweight the matching graph for the second
pass~\cite{fowler2013correlated}.
A detailed review of state-of-the-art decoding algorithms for surface codes can be found in Ref.~\cite{demarti2024decoding}.

Uncorrelated MWPM was used as the benchmark during
model development and optimization. We evaluate
decoding performance against both uncorrelated and
correlated MWPM.

\subsection{Neural-network (NN) decoders}

Neural networks can learn error correlations that matching must have specified manually, and recurrent networks are a natural fit for a stream of syndrome rounds.
Small surface codes have been decoded with classification by feedforward networks~\cite{varsamopoulos2018decoding}, and the same work discussed the time such a decoder needs in hardware.
A recurrent network with long short-term memory (LSTM) layers outperformed uncorrelated MWPM~\cite{baireuther2018machine} by detecting correlations between bit-flip and phase-flip errors. 
A follow-up~\cite{baireuther2019neural} applied the LSTM decoder to color codes under circuit-level noise.
Reference~\cite{gicev2023scalable} applied an NN decoder to surface codes of arbitrary size, up to code distances over 1,000, under depolarizing noise.
An NN decoder was found to beat correlated and uncorrelated MWPMs on small surface codes with distances d=3 and d=5 by handling correlated defects better~\cite{varbanov2025neural}.
AlphaQubit~\cite{bausch2024learning}, a recurrent, transformer-based decoder using analog readout information as input, outperformed correlated and uncorrelated MWPMs and tensor-network decoders. 
AlphaQubit~2~\cite{senior2025scalable} reaches near-optimal logical error rates for surface and color codes under realistic noise, and decodes surface codes up to distance 11 in real time, under 1~$\mu$s per cycle, on commercial accelerators.
The AlphaQubit and AlphaQubit~2 results, while promising, use a network too large to deploy on an FPGA.

\subsection{Knowledge distillation and quantization}

The knowledge in a large model or an ensemble can be distilled into a single smaller model that is easier to deploy, by training the small model on the large one's softened outputs~\cite{hinton2015distilling}.
MWPM was distilled into a graph-attention decoder trained on Google's experimental data~\cite{ikeda2025gnn}. 
They found no gain in accuracy, with training about five times slower.
Some of us used distillation to fold a mixture-of-experts model for qudit control into a single network for deployment on programmable logic~\cite{sanders2026fast}.
In Ref.~\cite{jacob2018quantization}, they introduced a quantization scheme for inference with integer arithmetic only, with a training procedure that simulates quantization so the network keeps its accuracy.

\subsection{FPGA motivation}

A decoder must be accurate, keep pace with the QEC cycle (about a microsecond for superconducting qubits), and integrate with the control system in hard real time to support logical operations~\cite{battistel2023realtime}. 
For example, Ref.~\cite{overwater2022neural} explored the hardware cost of fully connected feedforward neural-network decoders for small surface codes, and found performance competitive with the state of the art under 30~ns as ASICs and under 90~ns on FPGAs.

Some of us trained a neural network to infer control-pulse coefficients for single-qubit rotations~\cite{xu2022neural}, as an accelerator for quantum control on programmable logic, and later extended the work to arbitrary single-qubit rotations on an
embedded device \cite{bhat2025machine}.
Further, in Ref.~\cite{sanders2026fast}, some of us used machine-learning models to set control-pulse parameters for selective number-dependent arbitrary phase (SNAP) gates on microwave-cavity qudits, reaching gate trace infidelity near $10^{-3}$.
The Quantum Instrumentation Control Kit (QICK)~\cite{stefanazzi2022qick} is an open-source qubit controller built on Xilinx radio-frequency system-on-chip (RFSoC) FPGAs.
Some of us~\cite{diguglielmo2025end} embedded a neural network for transmon readout in the QICK with hls4ml and quantization-aware training, reaching 96\% single-shot fidelity with a latency of 32.25~ns and under 16\% of the FPGA's lookup tables.
For readout on FPGAs, HERQULES~\cite{maurya2023scaling} combines matched filters with a small neural network to detect relaxation errors, using under 8\% of an FPGA's lookup tables.
Multiplexed readout of five qubits was achieved in under 50~ns on an RFSoC with a quantization-aware network, losing 0.9\% of fidelity relative to floating point~\cite{gautam2026quantized}.
QubiCML~\cite{vora2024qubicml} combines real-time readout signal processing with neural-network inference on an FPGA for mid-circuit measurement, reaching 98.5\% fidelity within a 500~ns readout window and 54~ns of inference latency.

\subsection{FPGA-based real-time decoding and hls4ml}

Several decoders already run on FPGAs or ASICs.
For example, Ref.~\cite{liyanage2023scalable} implemented a distributed union-find decoder, Helios, on an FPGA.
In Ref.~\cite{barber2025realtime}, the Collision Clustering decoder was introduced and implemented on an FPGA and an ASIC.
In Ref.~\cite{caune2024demonstrating}, an FPGA decoder was integrated into the control system of a superconducting processor.
Micro Blossom~\cite{wu2025micro} accelerates exact MWPM on an FPGA.
Neural decoders have also reached FPGAs~\cite{zhang2023scalable,cicero2026low,yang2026realtime}.

Our FPGA workflow uses hls4ml, introduced to use high-level synthesis to build neural networks into FPGAs, and map resource use and latency against network hyperparameters~\cite{duarte2018fast}.
The package was subsequently extended toward low-power FPGA and ASIC implementations, with new Python APIs, quantization-aware pruning, and end-to-end FPGA workflows~\cite{fahim2021hls4ml}.

\subsection{Our Contributions}

The main contributions of this work are:
\begin{itemize}

    \item A GRU-based surface-code decoder architecture that achieves
    14.3--41.8\% lower logical error probabilities than
    uncorrelated MWPM on held-out test shots for
    single-basis $Z$-memory experiments at $d=5,7,9$
    and physical error rates of 0.3\%, 0.4\%, and 0.5\%.
    
    \item A joint GRU decoder architecture that supports both
    $X$- and $Z$-memory experiments through shared
    recurrent layers, reducing the total parameter
    count relative to separate single-basis decoders.

    \item A study of how recurrent depth and hidden
    width affect decoding performance and parameter
    efficiency at $d=5,7,9$.

    \item An evaluation of model compression at
    different code distances using knowledge
    distillation, post-training quantization,
    and quantization-aware training.

    \item FPGA synthesis of GRU decoders at different
    numerical precisions, with estimates of hardware
    resource usage, latency, and throughput.
\end{itemize}

\section{Methodology}
\label{sec:methodology}

\subsection{Dataset Generation and Evaluation}
\label{sec:data}

We simulate rotated surface-code memory experiments
\cite{fowler2012surface,bombin2007optimal} using Stim~1.16.0~\cite{gidney2021stim}
under circuit-level noise. A common physical error
probability $p$ is assigned to data-qubit depolarization
before syndrome-extraction rounds, depolarization after
Clifford gates, and basis-dependent Pauli errors after
resets and before measurements.

The neural decoders are studied at code distances
$d\in\{5,7,9\}$ with $r=d$ syndrome-extraction rounds,
yielding $N_{\mathrm{det}}=(d^2-1)d$ detectors per shot.
The $Z$- and $X$-memory experiments initialize the logical
qubit in $|0\rangle_L$ and $|+\rangle_L$, respectively,
and measure the corresponding logical observables.
The decoding task is to predict logical observable flips
from detection events.

All neural decoders are studied at $p=0.004$, with additional
single-basis $Z$-memory experiments at $p=0.003$ and $0.005$.

Evaluation pools are partitioned into validation,
selection, evaluation, and held-out test blocks.
The validation block is used to monitor training,
the selection block for checkpoint selection,
and the evaluation block for exploratory model
comparisons. The held-out test blocks are used
for final performance assessment. Comparisons
specified in advance are distinguished from
exploratory comparisons throughout this work.
The evaluation protocol is detailed in
Appendix~\ref{app:protocol}.

Decoding performance is quantified by the logical error
probability $p_L$, defined as the fraction of incorrectly
decoded shots over the full $r$-round memory experiment.
We benchmark against MWPM using PyMatching~2.4.0
\cite{higgott2022pymatching,higgott2025sparse}
on detector error models generated from the corresponding
Stim circuits with error decomposition enabled.
Both uncorrelated and correlated MWPM
\cite{fowler2013correlated} are considered;
unless stated otherwise, MWPM refers to
the uncorrelated decoder.

We report $p_L$ and the normalized logical error probability
$p_L/p_L^{\mathrm{MWPM}}$, with both decoders evaluated
on identical shots. For comparison with per-round results,
we also report the effective logical error probability
per round,
\begin{equation}
    \varepsilon_L =
    \frac{1}{2}\left[1-(1-2p_L)^{1/r}\right],
\end{equation}
assuming independent logical flips with constant probability
per round. We also report the logical error suppression
factor~\cite{google2025below},
\begin{equation}
    \Lambda_{d/(d+2)} =
    \frac{\varepsilon_L(d)}{\varepsilon_L(d+2)}.
\end{equation}
At a fixed physical error rate, $\Lambda_{d/(d+2)}$
measures how much the logical error probability per
round decreases when the code distance increases by
two. A value greater than 1 indicates error
suppression. This allows us to compare how well
different decoders scale with code distance.

For experiments with multiple training seeds,
we report the mean and sample standard deviation.
Error bars are defined in the corresponding figure
captions. Decoders are compared using an exact
two-sided McNemar test~\cite{mcnemar1947note} on identical shots, with a
per-comparison significance level of $\alpha=0.01$
for confirmatory comparisons, without
multiple-comparison correction.

For logical error ratios, paired 99\% confidence
intervals are estimated using the delta method.
Let $e_{\mathrm{GRU}}$ and $e_{\mathrm{MWPM}}$
denote the respective logical error counts and
$b$ and $c$ the discordant counts used in the
McNemar test. For the error ratio
$R=e_{\mathrm{GRU}}/e_{\mathrm{MWPM}}$, the
confidence interval is given by
\begin{equation}
R\exp\left(
\pm 2.576
\sqrt{\frac{b+c}
{e_{\mathrm{GRU}}e_{\mathrm{MWPM}}}}
\right).
\end{equation}

\subsection{Neural Decoder Architecture}
\label{sec:architecture}

We employ gated recurrent unit (GRU)
networks~\cite{cho2014learning} to process sequences
of detection events throughout surface-code memory
experiments. Both the single-basis and joint decoders
receive detection events from both stabilizer types,
allowing them to exploit potential correlations between
$X$- and $Z$-type detection events.

\begin{figure*}[t]
    \centering
    \includegraphics[width=\linewidth]{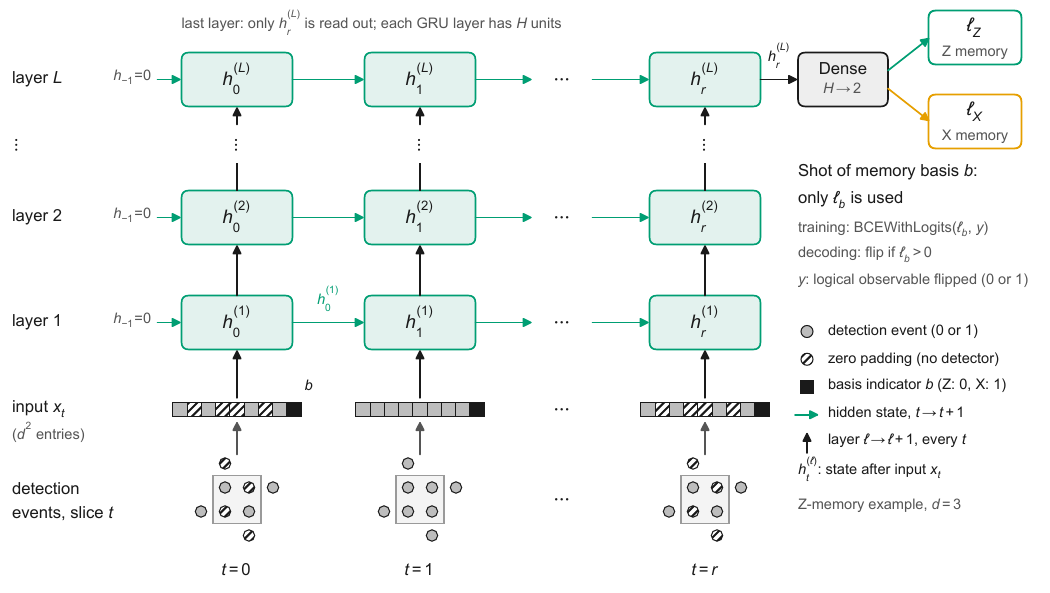}
    \caption{
    Architecture of the joint $X/Z$ GRU decoder,
    illustrated using a $d=3$ $Z$-memory experiment.
    Detection events are mapped into $r+1$ temporal
    slices, with zero padding at absent detector
    positions in the first and final slices.
    A memory-basis indicator $b$ is appended to
    each input vector.
    Horizontal arrows represent recurrent connections
    through time, while vertical arrows represent
    connections between successive GRU layers.
    The network consists of $L$ recurrent layers
    with $H$ hidden units per layer.
    The final hidden state $\mathbf{h}_r^{(L)}$
    is mapped to two logits corresponding to the
    $Z$- and $X$-memory decoding tasks, respectively.
    Only the logit corresponding to the input memory
    basis contributes to the training loss and
    decoding decision.
    Single-basis decoders follow the same recurrent
    architecture but omit the memory-basis indicator
    and use a single-output dense readout ($H\to1$).
    }
    \label{fig:joint_arch}
\end{figure*}

The joint $X/Z$ decoder shares recurrent layers
between $X$- and $Z$-memory experiments, reducing
the number of parameters required to support both
memory bases (Fig.~\ref{fig:joint_arch}).
In the Stim rotated memory circuits used in this study,
both stabilizer types are measured during syndrome
extraction, but each circuit defines a single logical
observable corresponding to its initialization and
final measurement basis. Consequently, each shot
provides a ground-truth label for only one logical
observable. The joint decoder therefore supports
both memory bases through parameter sharing,
rather than simultaneous decoding of both
logical error components of a single shot.

Detection events are mapped onto a common spatial detector
layout containing $d^2-1$ detector positions and organized
into $r+1$ temporal slices, where $r=d$ in this study.
The first and final slices are zero-padded at absent detector
positions to maintain a consistent input dimensionality.
Since the $X$- and $Z$-memory circuits have different
initialization and final measurement boundary conditions,
the sets of available detectors in these slices depend
on the memory basis. Zero padding does not distinguish
an absent detector from one that did not fire.
To distinguish these boundary conditions, we append
a binary memory-basis indicator $b$ to the input at
each timestep, with 0 for $Z$ memory and 1 for
$X$ memory. The indicator is fixed throughout each
shot and specifies the measurement basis, which is
known prior to decoding.

The resulting input tensor for the joint decoder
has dimensions
\begin{equation}
    (r+1)\times[(d^2-1)+1]
    = (d+1)\times d^2,
\end{equation}
corresponding to $6\times25$, $8\times49$, and $10\times81$
at code distances $d=5$, 7, and 9, respectively.

The input sequence is processed by one or more GRU
layers using the reset-before formulation, in which
the reset gate is applied to the previous hidden
state before the recurrent linear transformation:
\begin{equation}
    \tilde{\mathbf{h}}_t =
    \tanh\left(
        W_h\mathbf{x}_t
        + U_h(\mathbf{r}_t \odot \mathbf{h}_{t-1})
        + \mathbf{b}_h
    \right),
\end{equation}
where $\mathbf{r}_t$ is the reset gate and $\odot$
denotes element-wise multiplication.
A GRU layer with input dimension $D$ and hidden
dimension $H$ therefore contains $3H(D+H+1)$
trainable parameters, accounting for the input
weights, recurrent weights, and biases of the
update gate, reset gate, and candidate state.

Intermediate layers return the full output sequence, while
the final layer returns its final hidden state
$\mathbf{h}_{\mathrm{final}}$. A dense readout layer produces
two logits,
\begin{equation}
    \boldsymbol{\ell}
    =
    \begin{bmatrix}
        \ell_Z \\
        \ell_X
    \end{bmatrix}
    =
    W_{\mathrm{out}}\mathbf{h}_{\mathrm{final}}
    + \mathbf{b}_{\mathrm{out}},
\end{equation}
where $\ell_Z$ and $\ell_X$ correspond to predictions
of logical observable flips in the $Z$- and $X$-memory
experiments, respectively.
The dense readout layer contains $2(H+1)$ trainable
parameters for joint decoders and $H+1$ for
single-basis decoders. The total parameter count
is obtained by summing over all recurrent layers
and the dense readout layer.

During supervised training, the memory-basis index
identifies which of the two logits has a corresponding
ground-truth label. A basis-dependent mask therefore
restricts the binary cross-entropy loss to the logit
associated with each shot's memory basis. The loss is
averaged independently over shots in each basis and
then across bases represented in the batch.

The use of the basis index for output selection is
independent of its inclusion as an input feature:
the former determines which prediction is supervised,
while the latter conditions the recurrent representation
on the memory basis. During inference, the corresponding
logit is selected, and a logical observable flip is predicted
if its value exceeds zero.

We denote an architecture with $L$ recurrent layers
and $H$ hidden units per layer as $L\times H$.
The joint teacher models use $1\times280$,
$2\times280$, and $4\times280$ architectures
at $d=5,7,9$, respectively, corresponding to
257{,}602, 749{,}002, and 1{,}718{,}362 trainable
parameters. At $d=9$, the recurrent depth was increased
from three to four layers after the validation logical
error probability of the three-layer joint model
exceeded that of the corresponding single-basis
decoder by a factor of more than 1.5 in $Z$ memory
at epoch 100.

Single-basis decoders use the same detector layout and
reset-before GRU formulation, but omit the memory-basis
indicator and employ a single linear readout output.
We evaluate single-basis architectures with varying recurrent
widths and depths to investigate the relationship between
model capacity and decoding performance. Compact joint
students are trained through knowledge distillation
(Sec.~\ref{sec:distillation}).

\subsection{Training and Learning-Rate Selection}
\label{sec:training}

The floating-point GRU models are implemented
and trained using TensorFlow 2.15~\cite{abadi2016tensorflow} (Keras 2.15).

For the joint teacher and primary single-basis
decoders, $10^8$ fresh shots are generated on the
fly per memory basis per epoch, with a batch size
of $10^4$ shots per basis.
The joint teacher models are trained for 80 epochs
at $d=5,7$ and 240 epochs at $d=9$.

Models are trained using the Adam optimizer~\cite{kingma2015adam}
with global gradient-norm clipping at 0.64 and cosine
learning-rate decay~\cite{loshchilov2017sgdr} to $3\times10^{-5}$.
The primary decoder models use three warmup epochs
at $d=7$ and $d=9$, with no warmup at $d=5$.

Peak learning rates are selected through preliminary
training experiments, with values of $3\times10^{-3}$,
$10^{-3}$, and $5\times10^{-4}$ at $d=5$, 7, and 9,
respectively.

Additional experiments examining learning-rate
sensitivity across recurrent depths are presented
in Appendix~\ref{app:lr}.

The training configurations, including the number
of epochs, shots per epoch, and training seeds
for each model family, are summarized in
Table~\ref{tab:configs}.

\subsection{Knowledge Distillation}
\label{sec:distillation}

We use knowledge distillation~\cite{hinton2015distilling}
to train compact student decoders using predictions
from pretrained teacher models, whose parameters
remain fixed during distillation.
The student training objective is
\begin{equation}
    \mathcal{L}_{\mathrm{KD}} =
    \alpha\mathcal{L}_{\mathrm{hard}}
    +(1-\alpha)\mathcal{L}_{\mathrm{soft}},
\end{equation}
where $\alpha$ controls the contribution of the binary
cross-entropy (BCE) loss against ground-truth labels,
$\mathcal{L}_{\mathrm{hard}}$. The soft-label loss is
defined as
\begin{equation}
    \mathcal{L}_{\mathrm{soft}} =
    T^2\,\mathrm{BCE}\left(
        \sigma(z_t/T),\sigma(z_s/T)
    \right),
\end{equation}
where $z_t$ and $z_s$ are the teacher and student logits,
respectively, $T$ is the temperature, and $\sigma$ denotes
the sigmoid function. Both loss terms follow the
basis-dependent masking and averaging procedure described
in Sec.~\ref{sec:architecture}.

The distillation hyperparameters are selected through
preliminary single-basis experiments at $d=5$.
All joint students use $\alpha=0$ and $T=1$, with
teacher probabilities computed on each freshly generated
training batch.

The joint student architectures are selected based on
preliminary decoding experiments and FPGA resource estimates.
The students use $1\times140$, $4\times100$, and
$3\times200$ GRU configurations at $d=5$, 7, and 9,
respectively, containing 70{,}002, 226{,}102, and
650{,}802 trainable parameters.

Students inherit the peak learning rate and warmup
configuration of their corresponding teachers and are
trained for 160 epochs at $d=5$ and $d=7$, and 240 epochs
at $d=9$. Checkpoints are selected by minimizing the
combined logical error count across both memory bases
on the selection block over the second half of training.
Each student is trained with one seed.

The distilled students at $d=5$ and $d=7$ outperform
MWPM and are selected for FPGA implementation.
At $d=9$, the distilled student does not outperform
MWPM, and the $4\times280$ GRU teacher is retained
for FPGA implementation.

\subsection{Quantization}
\label{sec:quantization}

Post-training quantization (PTQ) is performed using
hls4ml with signed fixed-point arithmetic, rounding
(\texttt{AP\_RND}), and saturation (\texttt{AP\_SAT}).
Total bit widths are uniform across layers for each
numerical quantity, while integer bit widths are
determined by running the trained model in double
precision on the calibration samples and recording
the maximum absolute value of each quantity in
each layer:
\begin{equation}
    I = \max\left(1,
    \left\lfloor \log_2 \max |v| \right\rfloor + 2
    \right),
\end{equation}
where $v$ denotes the profiled numerical values,
with $I=1$ when all values are zero.
For the inputs and activation-table outputs, we use
maximum magnitudes of $1$ and $1-10^{-6}$, respectively,
which give $I=2$ and $I=1$.
The remaining bits are allocated to fractional precision.
For the 8-bit QAT model at $d=5$, we instead determine
the integer bit widths of weights and biases using the
99.9th percentile of their absolute values, since
maximum-based allocation leaves no fractional bits for
the input and recurrent weights
(Sec.~\ref{sec:quantization_results}).
Calibration samples are disjoint from those used to
evaluate quantized decoding performance.

Quantization-aware training
(QAT)~\cite{jacob2018quantization,coelho2021automatic}
is performed at $d=5$ and $7$ using a custom GRU
implementation in TensorFlow that emulates the
fixed-point arithmetic and 4096-entry sigmoid and
tanh lookup tables of the hls4ml GRU kernel, with
straight-through gradients~\cite{bengio2013estimating}.

We denote quantization configurations with a shared
arithmetic bit width by W$x$A$y$, where $x$ specifies
the bit width of weights and biases and $y$ specifies
the common bit width of inputs, recurrent states,
activation tables, accumulators, and output logits.
For mixed-precision configurations, we use W$x$S$y$C$z$,
where $x$, $y$, and $z$ specify the bit widths of
weights and biases; inputs, recurrent states, and
activation tables; and accumulators and output logits,
respectively.
The accumulator precision is fixed at 24 bits in
the W$x$S$y$C$z$ configurations.

QAT initializes from the selected floating-point students
and continues knowledge distillation with $\alpha=0$
and $T=1$ for 25 epochs, using $2\times10^7$ freshly
generated shots per memory basis per epoch. The learning
rate follows cosine decay from $3\times10^{-5}$ to
$3\times10^{-7}$. Checkpoints are selected by minimizing
the combined logical error count across both memory
bases on the selection block using the TensorFlow
emulator.

Quantized decoding performance is evaluated using
hls4ml C-simulation.

\subsection{FPGA Synthesis Workflow}
\label{sec:fpga}

The trained GRU models are converted using
hls4ml~\cite{duarte2018fast,fahim2021hls4ml,khoda2023}
(commit \texttt{1259e2b25}), with modifications
to the GRU stack implementation, including a
variable-bound output loop and a reshaped input read.
All models use the Resource strategy with parallel
I/O (\texttt{io\_parallel}) and non-stateful GRU layers.

The reuse factor (RF) controls the degree of multiplier
reuse during layer evaluation. Increasing the RF
generally reduces DSP utilization at the expense of
additional clock cycles. Reuse factors are varied to
investigate the trade-off between resource utilization
and inference latency. The GRU layers use the requested
RF, while the output dense layer requests
$\max(\mathrm{RF},35)$.
When this value is invalid for the dense layer,
hls4ml selects the nearest valid reuse factor.
The resulting dense-layer RFs are 35 or 70 at $d=5$,
100 at $d=7$, and 560 at $d=9$.
All designs target a clock frequency of 200~MHz.

The sigmoid and tanh activation functions use
4096-entry lookup tables over the intervals
$[-8,8)$ and $[-4,4)$, respectively.

FPGA synthesis targets the AMD Virtex UltraScale+
VU13P and VU19P devices. The VU13P designs use the
Vivado backend of hls4ml with Vivado HLS and Vivado
2020.1, while the VU19P designs use the Vitis backend
with Vitis HLS and Vivado 2024.1.

Resource utilization and timing slack are obtained
from out-of-context Vivado logic synthesis.
Worst-case inference latency and initiation interval
(II) are obtained from HLS synthesis reports and
converted to time using the target clock period
of 5~ns.
Latency measures the time required to decode a
complete shot, while II determines the minimum
interval between successive input shots.
The designs process complete syndrome sequences
and do not perform round-by-round streaming decoding.

\section{Results}
\label{sec:results}

\subsection{GRU Decoding Performance}
\label{sec:gru_results}

\begin{figure*}[t]
  \centering
  \includegraphics[width=0.8\textwidth]{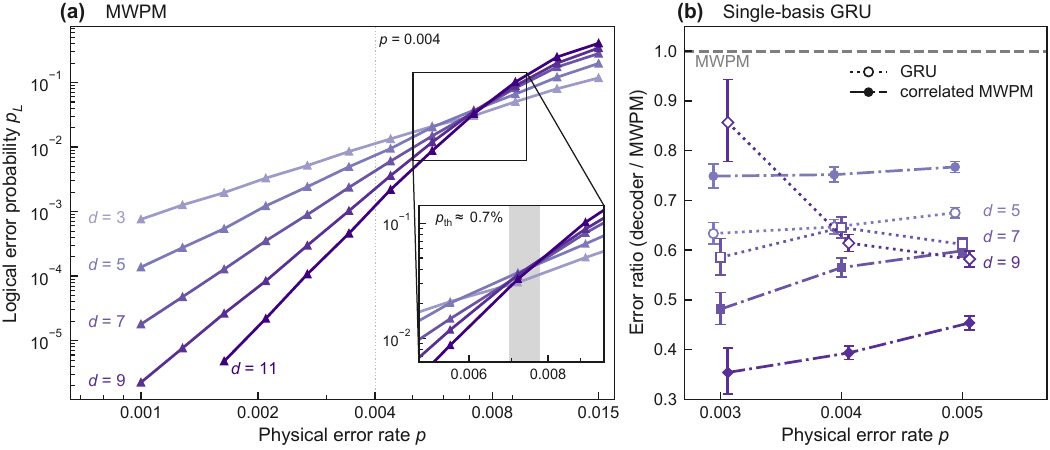}
  \caption{
  (a) Uncorrelated MWPM logical error probability $p_L$ versus
  physical error rate $p$ for $Z$-memory experiments
  ($r=d$, $d=3$--$11$, where $r$ counts the number of rounds
  of error correction and $d$ is the code distance).
  Lines connect simulated points;
  points with fewer than 100 logical errors are omitted.
  The dotted line marks $p=0.004$.
  The inset shows the threshold crossing region, with the shaded
  band indicating the variation in threshold estimates across
  retained fitting windows and minimum code distances
  (Appendix~\ref{app:threshold}).
  (b) Logical error ratios of single-basis $Z$-memory
  GRU decoders and correlated MWPM relative to
  uncorrelated MWPM on the held-out test sets.
  Filled markers connected by dash-dotted lines
  represent correlated MWPM.
  Error bars represent paired 99\% confidence intervals.
  GRU results at $p=0.004$ and all correlated MWPM
  comparisons are exploratory.
  Markers are offset horizontally for clarity.
  }
  \label{fig:threshold}
\end{figure*}

A finite-size scaling collapse of the uncorrelated
MWPM data (Appendix~\ref{app:threshold}) yields a
threshold estimate of $p_{\mathrm{th}}\approx0.70\%$.
All physical error rates considered in the GRU
experiments ($p\leq0.005$) lie below the threshold
estimates obtained across the investigated fitting
domains [Fig.~\ref{fig:threshold}(a)].

Across the investigated code distances and physical
error rates, the single-basis $Z$-memory GRU decoders
outperform MWPM in all nine configurations
[Fig.~\ref{fig:threshold}(b)], with reductions in
logical error probability ranging from 14.3\%
to 41.8\%.
The smaller improvement at $d=9$ and $p=0.003$
may reflect incomplete convergence, as the logical
error ratio on the checkpoint-selection block
continues to decrease from 0.94 at epoch 200
to 0.87 at epoch 240.

\begin{figure*}[t]
    \centering
    \includegraphics[width=0.8\textwidth]
    {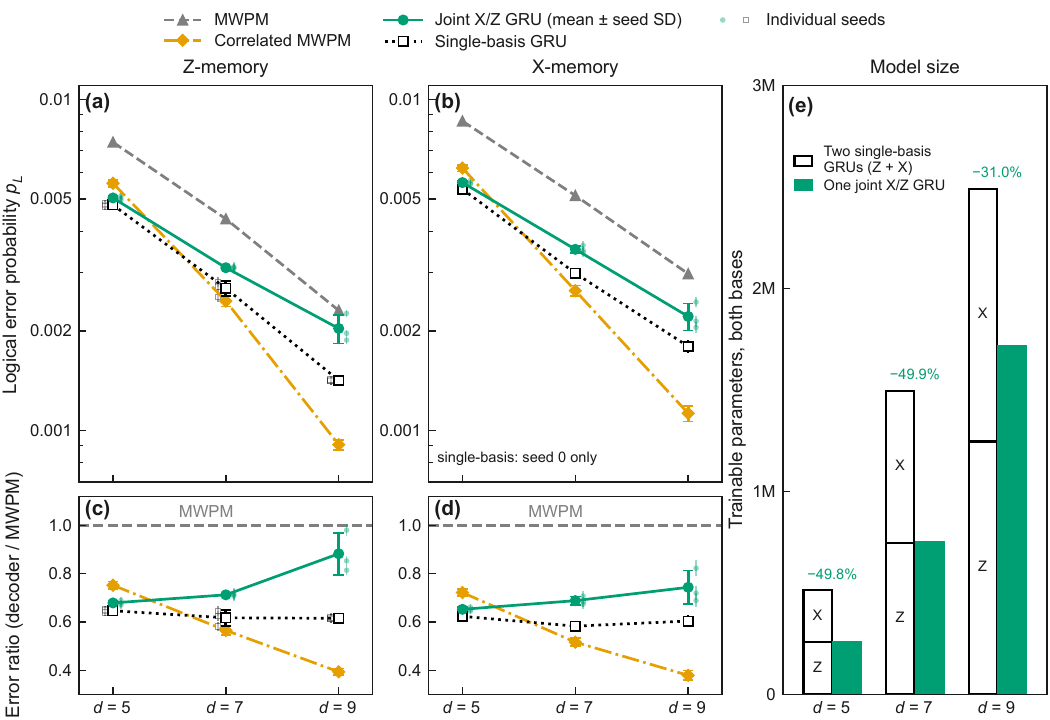}
    \caption{
    Logical error probabilities (a,b) and corresponding
    ratios relative to uncorrelated MWPM (c,d) for joint
    and single-basis GRU decoders and correlated MWPM
    at $p=0.004$ on the held-out test sets.
    Left and right panels correspond to $Z$ and $X$
    memory, respectively.
    For the joint $X/Z$ and single-basis $Z$ GRU
    decoders, markers and thick error bars represent
    the mean and sample standard deviation across
    three training seeds. Small markers indicate
    individual seed results.
    Single-basis $X$ results correspond to one training
    seed per configuration.
    Thin error bars represent 99\% sampling intervals,
    binomial for $p_L$ and paired for the error ratios.
    All GRU comparisons are exploratory except the
    $d=9$ joint seed-0 comparisons against uncorrelated
    MWPM, which were specified in advance.
    The single-basis $X$ result at $d=9$ was obtained
    from a subsequent evaluation of the test block.
    Panel (e) compares the total trainable parameter
    count for supporting both memory bases using two
    separate single-basis GRUs or one joint GRU.
    Percentages indicate the reduction in parameter
    count achieved by joint decoding.
    }
    \label{fig:joint_combined}
\end{figure*}

The decoding advantage also extends to networks
that share recurrent layers between memory bases.
At $p=0.004$, the joint $X/Z$ GRU models achieve
lower mean logical error probabilities than
uncorrelated MWPM at all three code distances
in both memory bases
(Fig.~\ref{fig:joint_combined}).
Across three training seeds, the mean reduction
in logical error probability ranges from 11.8\%
to 34.8\% (Table~\ref{tab:test}).
All 18 seed--basis comparisons yield lower observed
logical error probabilities than MWPM, with 17
comparisons yielding McNemar $P<0.01$.
The increased seed-to-seed variability at $d=9$,
particularly in $Z$ memory, suggests greater
sensitivity to the training procedure at larger
code distances.
The statistical scope of these comparisons is
described in Appendix~\ref{app:protocol}.

The noise characteristics of the underlying
syndrome-extraction circuit also influence
decoding performance.
The asymmetry in MWPM logical error probabilities
between $X$ and $Z$ memory is consistent with
the additional depolarizing noise following
Hadamard gates on the $X$-stabilizer ancillas
in Stim's generated surface-code circuits.
Removing this noise contribution reduces the
$X$-memory logical error probability by approximately
12\% and 18\% at $d=5$ and $d=7$, respectively,
with the remaining differences between memory
bases consistent with statistical uncertainty
(Appendix~\ref{app:xz_h_noise}).

The relative advantage of neural decoding depends
on the treatment of error correlations in the
classical benchmark.
Compared with correlated MWPM on the same test shots
at $p=0.004$, the GRU decoders retain their decoding
advantage only at $d=5$, with logical error ratios
of 0.860 and 0.864 for the single-basis $Z$- and
$X$-memory decoders, respectively, and approximately
0.90 for the joint decoders.
For $d=7$ and $9$, correlated MWPM achieves lower
logical error probabilities, with GRU-to-MWPM ratios
of 1.09--1.13 and 1.56--1.59 for single-basis decoders,
1.26--1.33 and 1.96--2.24 for joint decoders, and
1.6--1.8 and 3.3--3.8 for distilled students,
respectively.
The performance gap widens with code distance
for all three model classes.

The single-basis $Z$-memory GRU decoders consistently
outperform uncorrelated MWPM across three training
seeds at $p=0.004$.
Their mean logical error ratios remain approximately
constant across the investigated code distances,
with the largest seed-to-seed variation observed
at $d=7$ (Fig.~\ref{fig:joint_combined}).
The effective logical error probabilities per round
and corresponding suppression factors
(Table~\ref{tab:per_round}) further indicate that
the single-basis GRU decoders achieve error
suppression comparable to that of uncorrelated
MWPM in both memory bases.
The joint GRU exhibits weaker suppression,
particularly between $d=7$ and $d=9$.

Sharing recurrent layers between memory bases
introduces a trade-off between decoding performance
and total parameter count
(Fig.~\ref{fig:joint_combined}).
Although the single-basis decoders achieve lower
logical error probabilities in both memory bases,
joint decoding reduces the total parameter count
required to support both bases by 49.8\% at $d=5$,
49.9\% at $d=7$, and 31.0\% at $d=9$
[Fig.~\ref{fig:joint_combined}(e)].
The smaller reduction at $d=9$ reflects the
additional recurrent layer used by the joint model.
This trade-off is relevant to hardware-constrained
implementations in which multiple decoding
functions must share limited computational
resources.

\begin{table*}
\caption{\label{tab:test}Test results of the FP32 joint $X/Z$ GRU at $p = 0.004$, three training seeds.
$p_L$ in units of $10^{-3}$; ratios are GRU errors divided by MWPM errors on the same shots, with a paired 99\%
sampling interval from the discordant counts; $P$ is the exact two-sided McNemar test against uncorrelated MWPM. Only
the $d = 9$ seed-0 comparisons with uncorrelated MWPM were specified in advance; all other $P$ values are exploratory
and not corrected for multiple comparisons. ``Mean'': mean $\pm$ sample standard deviation over the three seeds
(variation between training seeds). ``99\% sampling'': the same mean with its 99\% interval from resampling the test
shots jointly for all seeds and both MWPM decoders (sampling uncertainty only). Shots per basis: $2 \times 10^6$ at
$d = 5, 7$; $6 \times 10^6$ ($Z$) and $2 \times 10^6$ ($X$) at $d = 9$.}
\footnotesize
\begin{ruledtabular}
\begin{tabular}{llcccccccc}
 & & \multicolumn{2}{c}{$p_L$ ($10^{-3}$)} & \multicolumn{2}{c}{$p_L$ / MWPM} & \multicolumn{2}{c}{$p_L$ / correlated MWPM} & \multicolumn{2}{c}{$P$ vs MWPM} \\
$d$ & Decoder & $Z$ & $X$ & $Z$ & $X$ & $Z$ & $X$ & $Z$ & $X$ \\
\colrule
5 & MWPM & $7.421$ & $8.593$ & & & & & & \\
 & Correlated MWPM & $5.579$ & $6.200$ & & & & & & \\
 & Joint $X/Z$, seed 0 & $5.116$ & $5.682$ & $0.689^{+0.015}_{-0.015}$ & $0.661^{+0.014}_{-0.014}$ & $0.92^{+0.02}_{-0.02}$ & $0.92^{+0.02}_{-0.02}$ & $<10^{-300}$ & $<10^{-300}$ \\
 & Joint $X/Z$, seed 1 & $4.968$ & $5.542$ & $0.670^{+0.015}_{-0.015}$ & $0.645^{+0.014}_{-0.014}$ & $0.89^{+0.02}_{-0.02}$ & $0.89^{+0.02}_{-0.02}$ & $<10^{-300}$ & $<10^{-300}$ \\
 & Joint $X/Z$, seed 2 & $5.027$ & $5.590$ & $0.677^{+0.015}_{-0.015}$ & $0.651^{+0.014}_{-0.014}$ & $0.90^{+0.02}_{-0.02}$ & $0.90^{+0.02}_{-0.02}$ & $<10^{-300}$ & $<10^{-300}$ \\
 & Joint $X/Z$, mean & $5.04 \pm 0.07$ & $5.60 \pm 0.07$ & $0.679 \pm 0.010$ & $0.652 \pm 0.008$ & $0.903 \pm 0.013$ & $0.904 \pm 0.011$ & & \\
 & \quad 99\% sampling & $5.037^{+0.122}_{-0.120}$ & $5.605^{+0.126}_{-0.126}$ & $0.679^{+0.013}_{-0.013}$ & $0.652^{+0.012}_{-0.012}$ & $0.90^{+0.02}_{-0.02}$ & $0.90^{+0.02}_{-0.02}$ & & \\
\colrule
7 & MWPM & $4.354$ & $5.123$ & & & & & & \\
 & Correlated MWPM & $2.461$ & $2.645$ & & & & & & \\
 & Joint $X/Z$, seed 0 & $3.106$ & $3.501$ & $0.713^{+0.023}_{-0.022}$ & $0.683^{+0.021}_{-0.020}$ & $1.26^{+0.05}_{-0.04}$ & $1.32^{+0.05}_{-0.05}$ & $3 \times 10^{-173}$ & $4 \times 10^{-241}$ \\
 & Joint $X/Z$, seed 1 & $3.079$ & $3.622$ & $0.707^{+0.023}_{-0.022}$ & $0.707^{+0.021}_{-0.021}$ & $1.25^{+0.05}_{-0.04}$ & $1.37^{+0.05}_{-0.05}$ & $7 \times 10^{-182}$ & $4 \times 10^{-204}$ \\
 & Joint $X/Z$, seed 2 & $3.119$ & $3.452$ & $0.716^{+0.023}_{-0.022}$ & $0.674^{+0.021}_{-0.020}$ & $1.27^{+0.05}_{-0.04}$ & $1.31^{+0.05}_{-0.04}$ & $1 \times 10^{-170}$ & $5 \times 10^{-259}$ \\
 & Joint $X/Z$, mean & $3.102 \pm 0.021$ & $3.52 \pm 0.09$ & $0.712 \pm 0.005$ & $0.688 \pm 0.017$ & $1.261 \pm 0.008$ & $1.33 \pm 0.03$ & & \\
 & \quad 99\% sampling & $3.102^{+0.091}_{-0.090}$ & $3.525^{+0.095}_{-0.094}$ & $0.712^{+0.020}_{-0.019}$ & $0.688^{+0.018}_{-0.017}$ & $1.26^{+0.04}_{-0.04}$ & $1.33^{+0.04}_{-0.04}$ & & \\
\colrule
9 & MWPM & $2.304$ & $2.974$ & & & & & & \\
 & Correlated MWPM & $0.907$ & $1.127$ & & & & & & \\
 & Joint $X/Z$, seed 0 & $1.966$ & $2.444$ & $0.853^{+0.022}_{-0.021}$ & $0.822^{+0.033}_{-0.032}$ & $2.17^{+0.08}_{-0.07}$ & $2.17^{+0.12}_{-0.11}$ & $2 \times 10^{-59}$ & $2 \times 10^{-37}$ \\
 & Joint $X/Z$, seed 1 & $2.258$ & $2.139$ & $0.980^{+0.024}_{-0.024}$ & $0.719^{+0.030}_{-0.029}$ & $2.49^{+0.09}_{-0.09}$ & $1.90^{+0.11}_{-0.10}$ & $0.035$ & $9 \times 10^{-98}$ \\
 & Joint $X/Z$, seed 2 & $1.875$ & $2.047$ & $0.814^{+0.021}_{-0.021}$ & $0.689^{+0.029}_{-0.028}$ & $2.07^{+0.07}_{-0.07}$ & $1.82^{+0.10}_{-0.10}$ & $7 \times 10^{-95}$ & $1 \times 10^{-121}$ \\
 & Joint $X/Z$, mean & $2.03 \pm 0.20$ & $2.21 \pm 0.21$ & $0.88 \pm 0.09$ & $0.74 \pm 0.07$ & $2.24 \pm 0.22$ & $1.96 \pm 0.18$ & & \\
 & \quad 99\% sampling & $2.033^{+0.040}_{-0.039}$ & $2.210^{+0.072}_{-0.071}$ & $0.882^{+0.019}_{-0.019}$ & $0.743^{+0.025}_{-0.025}$ & $2.24^{+0.07}_{-0.07}$ & $1.96^{+0.10}_{-0.10}$ & & \\
\end{tabular}
\end{ruledtabular}
\end{table*}

\begin{table*}
\caption{\label{tab:per_round}Per-round logical error $\varepsilon_L = [1 - (1 - 2 p_L)^{1/r}]/2$ with $r = d$ rounds,
and suppression factor $\Lambda_{d/(d+2)} = \varepsilon_L(d) / \varepsilon_L(d + 2)$, on the test shots of
Table~\ref{tab:test} at $p = 0.004$. A different model is trained at each $d$. Joint $X/Z$ and single-basis $Z$ GRUs:
$\varepsilon_L$ is the mean over three training seeds $\pm$ the sample standard deviation over seeds $\pm$ the
sampling standard error of the mean; $\Lambda$ is the ratio of seed means $\pm$ the standard errors of the seed means
propagated in quadrature (a propagated uncertainty, not a standard deviation of $\Lambda$ over seeds, since seeds are
not paired across $d$). Other rows: one model, $\pm$ sampling standard error. Brackets (below each $\Lambda$): 99\% sampling interval of
$\Lambda$ from resampling the test shots, independently at each $d$.}
\footnotesize
\setlength{\tabcolsep}{2pt}
\renewcommand{\arraystretch}{1.15}
\begin{ruledtabular}
\begin{tabular}{llccccc}
 & & \multicolumn{3}{c}{$\varepsilon_L$ ($10^{-3}$)} & & \\
Decoder & Basis & $d = 5$ & $d = 7$ & $d = 9$ & $\Lambda_{5/7}$ & $\Lambda_{7/9}$ \\
\colrule
MWPM & $Z$ & $1.493 \pm 0.012$ & $0.624 \pm 0.007$ & $0.2566 \pm 0.0022$ & $\begin{array}{@{}c@{}}\rule{0pt}{2.6ex}2.39 \\ {[2.31, 2.48]}\rule[-1.2ex]{0pt}{0pt}\end{array}$ & $\begin{array}{@{}c@{}}\rule{0pt}{2.6ex}2.43 \\ {[2.35, 2.52]}\rule[-1.2ex]{0pt}{0pt}\end{array}$ \\
 & $X$ & $1.731 \pm 0.013$ & $0.735 \pm 0.007$ & $0.331 \pm 0.004$ & $\begin{array}{@{}c@{}}\rule{0pt}{2.6ex}2.35 \\ {[2.28, 2.43]}\rule[-1.2ex]{0pt}{0pt}\end{array}$ & $\begin{array}{@{}c@{}}\rule{0pt}{2.6ex}2.22 \\ {[2.13, 2.32]}\rule[-1.2ex]{0pt}{0pt}\end{array}$ \\
Correlated MWPM & $Z$ & $1.121 \pm 0.011$ & $0.352 \pm 0.005$ & $0.1008 \pm 0.0014$ & $\begin{array}{@{}c@{}}\rule{0pt}{2.6ex}3.18 \\ {[3.04, 3.32]}\rule[-1.2ex]{0pt}{0pt}\end{array}$ & $\begin{array}{@{}c@{}}\rule{0pt}{2.6ex}3.49 \\ {[3.32, 3.67]}\rule[-1.2ex]{0pt}{0pt}\end{array}$ \\
 & $X$ & $1.246 \pm 0.011$ & $0.379 \pm 0.005$ & $0.1253 \pm 0.0026$ & $\begin{array}{@{}c@{}}\rule{0pt}{2.6ex}3.29 \\ {[3.15, 3.43]}\rule[-1.2ex]{0pt}{0pt}\end{array}$ & $\begin{array}{@{}c@{}}\rule{0pt}{2.6ex}3.02 \\ {[2.84, 3.23]}\rule[-1.2ex]{0pt}{0pt}\end{array}$ \\
Joint $X/Z$ GRU & $Z$ & $1.012 \pm 0.015 \pm 0.009$ & $0.4443 \pm 0.0030 \pm 0.0049$ & $0.2263 \pm 0.0223 \pm 0.0017$ & $\begin{array}{@{}c@{}}\rule{0pt}{2.6ex}2.28 \pm 0.02 \\ {[2.19, 2.36]}\rule[-1.2ex]{0pt}{0pt}\end{array}$ & $\begin{array}{@{}c@{}}\rule{0pt}{2.6ex}1.96 \pm 0.11 \\ {[1.89, 2.03]}\rule[-1.2ex]{0pt}{0pt}\end{array}$ \\
 & $X$ & $1.126 \pm 0.014 \pm 0.010$ & $0.505 \pm 0.013 \pm 0.005$ & $0.246 \pm 0.023 \pm 0.003$ & $\begin{array}{@{}c@{}}\rule{0pt}{2.6ex}2.23 \pm 0.04 \\ {[2.15, 2.31]}\rule[-1.2ex]{0pt}{0pt}\end{array}$ & $\begin{array}{@{}c@{}}\rule{0pt}{2.6ex}2.05 \pm 0.12 \\ {[1.97, 2.14]}\rule[-1.2ex]{0pt}{0pt}\end{array}$ \\
Single-basis $Z$ GRU & $Z$ & $0.963 \pm 0.009 \pm 0.009$ & $0.385 \pm 0.020 \pm 0.005$ & $0.1577 \pm 0.0008 \pm 0.0015$ & $\begin{array}{@{}c@{}}\rule{0pt}{2.6ex}2.50 \pm 0.08 \\ {[2.41, 2.61]}\rule[-1.2ex]{0pt}{0pt}\end{array}$ & $\begin{array}{@{}c@{}}\rule{0pt}{2.6ex}2.44 \pm 0.08 \\ {[2.35, 2.53]}\rule[-1.2ex]{0pt}{0pt}\end{array}$ \\
Single-basis $X$ GRU\footnotemark[1] & $X$ & $1.076 \pm 0.010$ & $0.427 \pm 0.006$ & $0.200 \pm 0.003$ & $\begin{array}{@{}c@{}}\rule{0pt}{2.6ex}2.52 \\ {[2.41, 2.62]}\rule[-1.2ex]{0pt}{0pt}\end{array}$ & $\begin{array}{@{}c@{}}\rule{0pt}{2.6ex}2.14 \\ {[2.03, 2.26]}\rule[-1.2ex]{0pt}{0pt}\end{array}$ \\
Distilled student, FP32\footnotemark[2] & $Z$ & $1.168 \pm 0.011$ & $0.574 \pm 0.006$ & $0.3305 \pm 0.0025$ & $\begin{array}{@{}c@{}}\rule{0pt}{2.6ex}2.03 \\ {[1.96, 2.11]}\rule[-1.2ex]{0pt}{0pt}\end{array}$ & $\begin{array}{@{}c@{}}\rule{0pt}{2.6ex}1.74 \\ {[1.68, 1.80]}\rule[-1.2ex]{0pt}{0pt}\end{array}$ \\
 & $X$ & $1.271 \pm 0.011$ & $0.672 \pm 0.007$ & $0.478 \pm 0.005$ & $\begin{array}{@{}c@{}}\rule{0pt}{2.6ex}1.89 \\ {[1.83, 1.96]}\rule[-1.2ex]{0pt}{0pt}\end{array}$ & $\begin{array}{@{}c@{}}\rule{0pt}{2.6ex}1.41 \\ {[1.35, 1.46]}\rule[-1.2ex]{0pt}{0pt}\end{array}$ \\
\end{tabular}
\end{ruledtabular}
\footnotetext[1]{Seed 0 only; at $d = 9$ scored in a second read of the $d = 9$ $X$ test block. Exploratory: not specified in advance.}
\footnotetext[2]{At $d = 5$ and 7, scored in the first read of the same test shots; no per-shot outcomes were saved, so their sampling uncertainty comes from binomial resampling of the error counts.}
\end{table*}

\subsection{Architecture Scaling}
\label{sec:architecture_scaling}

We investigate how the allocation of model capacity
between recurrent depth and hidden width influences
decoding performance for single-basis $Z$-memory
experiments at $p=0.004$.
Results are obtained on the evaluation block,
predominantly using one training seed per
configuration.
The comparisons characterize performance under
finite training budgets rather than at convergence.

\begin{figure*}[t]
    \centering
    \includegraphics[width=0.8\textwidth]
    {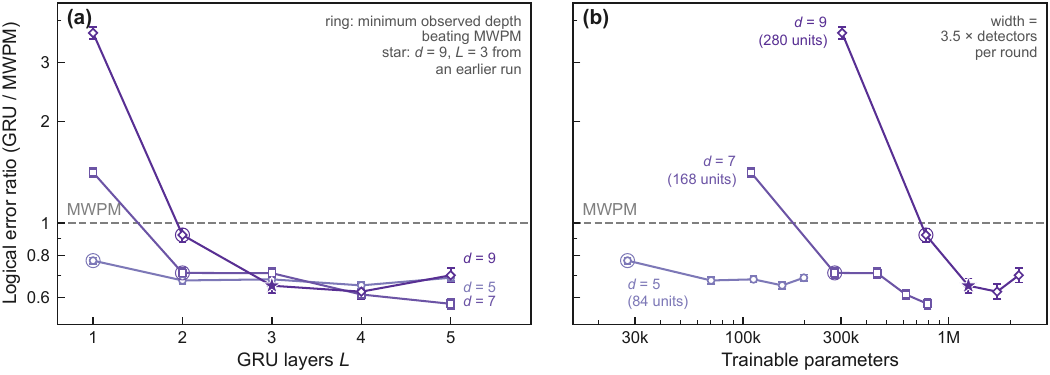}
    \caption{
    Logical error ratios relative to uncorrelated MWPM as a function
    of (a) recurrent depth and (b) trainable parameter
    count for single-basis $Z$-memory GRUs at $p=0.004$.
    Hidden widths are 84, 168, and 280 units, with peak
    learning rates of $3\times10^{-3}$, $10^{-3}$, and
    $5\times10^{-4}$ at $d=5,7,9$, respectively.
    Training budgets are 80 epochs at $d=5,7$ and
    160 epochs at $d=9$.
    Rings identify the shallowest architecture
    outperforming MWPM within each tested width.
    The star denotes an earlier $d=9$, $L=3$
    configuration trained using a different
    training-shot stream and checkpoint-selection procedure. Error bars are paired 99\% confidence intervals on the ratio, from the shots on which exactly one of the GRU and MWPM fails.
    } 
    \label{fig:depth_vs_distance}
\end{figure*}

The relationship between recurrent depth and
decoding performance depends on the code distance.
Figure~\ref{fig:depth_vs_distance} compares
architectures with hidden widths fixed at 3.5 times
the number of detectors per round.\footnote{
The ratio of 3.5 corresponds to the 280-unit width
at $d=9$, which gave the best performance among
the widths tested in preliminary three-layer GRU
experiments. The same ratio gives 84 and 168
hidden units at $d=5$ and $d=7$, respectively.
}

Learning rates and training budgets are adjusted
for each code distance.
Adding a second recurrent layer substantially
improves decoding performance at all three
investigated code distances.
Beyond two layers, performance largely saturates
at $d=5$, improves further at $d=7$, and exhibits
a nonmonotonic dependence on depth at $d=9$.

The observed depth dependence is also influenced
by the optimization procedure.
At $d=9$, changing the peak learning rate alters
both the relative performance of different recurrent
depths and the best-performing architecture
(Appendix~\ref{app:lr}).
Consequently, architecture comparisons under a
common training configuration may reflect
differences in optimization dynamics as well as
differences in representational capacity.

\begin{figure*}[t]
    \centering
    \includegraphics[width=0.8\textwidth]
    {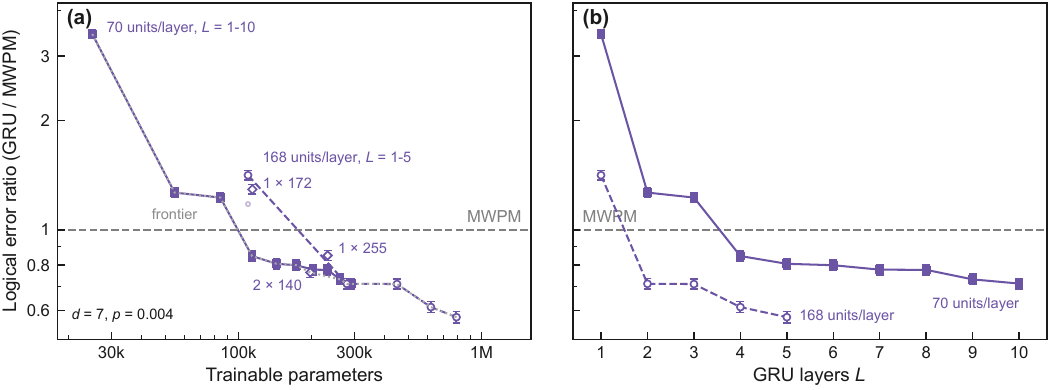}
    \caption{
    The same model comparisons are shown as a function of (a) trainable parameter count and (b) recurrent
    depth for single-basis $Z$-memory GRUs at $d=7$
    and $p=0.004$. 
    The vertical axis shows logical error ratios
    relative to uncorrelated MWPM.
    The solid and dashed purple lines connect
    architectures with 70 and 168 hidden units per
    recurrent layer, respectively.
    The dotted gray line traces the best observed
    performance within increasing parameter budgets,
    using one training run per architecture.
    Faint markers indicate additional training seeds, and diamond markers denote architectures outside the two width families.  Error bars are paired 99\% confidence intervals on the ratio, from the
    shots on which exactly one of the GRU and MWPM fails; additional seeds are shown without error bars.
    }
    \label{fig:param_scaling}
\end{figure*}

Total parameter count alone does not characterize
the decoding performance of a recurrent network.
Figure~\ref{fig:param_scaling} examines the
allocation of model capacity between recurrent
depth and hidden width at $d=7$.
Comparisons between architectures with similar
parameter counts show that deeper networks
outperform single-layer networks within the
investigated training budgets.
Among multilayer architectures, however,
performance differences are generally smaller,
suggesting greater flexibility in the allocation
of parameters between depth and width.

Increasing recurrent depth can partially compensate
for a narrower hidden representation.
Within the tested architectures, the 70-unit GRU
first outperforms MWPM at four recurrent layers,
whereas the 168-unit GRU achieves this with two
layers.
The best observed performance is achieved by
the largest architecture tested, a five-layer
GRU with 168 hidden units per layer and
approximately $7.9\times10^5$ parameters,
which reduces the logical error probability
by 42.4\% relative to MWPM.

These results motivate considering recurrent
depth and hidden width as distinct architectural
design variables rather than using total parameter
count as the sole measure of model capacity.
For hardware-constrained decoding, different
allocations of a comparable parameter budget
may provide opportunities to balance decoding
performance against hardware execution
requirements.

\subsection{Knowledge Distillation and Model Compression}
\label{sec:distillation_results}

The architectural scaling results motivate the use of
knowledge distillation to mitigate the performance loss
associated with reducing model capacity.
To isolate the contribution of distillation, we compare
single-basis $Z$-memory students trained with soft and
hard labels under otherwise identical training conditions
(Table~\ref{tab:kd_pairs}).

At $d=5$, distillation partially compensates for the
performance loss associated with reducing the hidden
width to 70 units, whereas its benefit is negligible
for the larger 140-unit student.
This suggests that the usefulness of teacher-provided
information may depend on the representational capacity
of the student.
However, the results at $d=7$ indicate that this benefit
does not extend uniformly across architectures:
distillation slightly degrades performance for the
larger student and improves the smaller student,
but not sufficiently to recover an advantage over MWPM.
Overall, distillation only partially offsets the
performance loss associated with reduced model
capacity, although these comparisons are limited
to individual training seeds.

\begin{table*}
\caption{\label{tab:kd_pairs}Distilled ($\alpha = 0$, $T = 1$) versus hard-label single-basis $Z$ students of
identical architecture at $p = 0.004$, trained on the same shots with the same schedule and initialization (one seed
each). Ratios are GRU errors divided by MWPM errors on the evaluation block ($1.8 \times 10^6$ shots); $P$ is the
exact two-sided McNemar test between the two students. Each ratio carries a paired 99\% sampling interval from the
shots on which only one of the two decoders fails. Architecture is GRU layers $\times$ units. Exploratory comparisons
on a development block.}
\begin{ruledtabular}
\begin{tabular}{lcrccccc}
 & & & & \multicolumn{2}{c}{$p_L/p_L^{\mathrm{MWPM}}$} & & \\
$d$ & Student & Params & Epochs & Hard-label & Distilled & Distilled / hard-label & $P$ \\
\colrule
5 & $1 \times 140$ & 69{,}441 & 80 & $0.684^{+0.016}_{-0.015}$ & $0.680^{+0.015}_{-0.015}$ & $0.995^{+0.017}_{-0.016}$ & $0.41$ \\
 & $1 \times 70$ & 20{,}021 & 80 & $0.875^{+0.018}_{-0.018}$ & $0.810^{+0.017}_{-0.017}$ & $0.926^{+0.017}_{-0.016}$ & $1 \times 10^{-28}$ \\
 & $1 \times 70$ & 20{,}021 & 160 & $0.852^{+0.018}_{-0.018}$ & $0.787^{+0.017}_{-0.017}$ & $0.923^{+0.017}_{-0.017}$ & $5 \times 10^{-30}$ \\
\colrule
7 & $2 \times 140$ & 197{,}541 & 80 & $0.764^{+0.025}_{-0.024}$ & $0.785^{+0.025}_{-0.025}$ & $1.028^{+0.029}_{-0.028}$ & $0.0099$ \\
 & $2 \times 70$ & 54{,}671 & 80 & $1.266^{+0.038}_{-0.037}$ & $1.218^{+0.037}_{-0.036}$ & $0.962^{+0.022}_{-0.022}$ & $1 \times 10^{-5}$ \\
\end{tabular}
\end{ruledtabular}
\end{table*}

For joint $X/Z$ decoding, we achieve substantial
architectural compression while preserving an advantage
over MWPM at $d=5$ and $d=7$ in both memory bases
(Table~\ref{tab:test_students}).
The corresponding compression factors are 3.68 and
3.31, respectively.
Despite comparable compression factors, the smaller
performance margin over MWPM at $d=7$ illustrates
the increasing difficulty of preserving decoding
performance under architectural compression.
The students at both distances are trained for twice
as many epochs as their teachers, and the contribution
of distillation is not isolated in these joint-model
experiments.

At $d=9$, reducing both recurrent depth and hidden
width degrades decoding performance below that of
MWPM, even with a smaller compression factor of 2.64.
Taken together with the architecture scaling results,
this finding points to more stringent model capacity
requirements at larger code distances.
Given the sensitivity to reduced model capacity at
$d=9$, we turn to numerical precision reduction as
a means of improving hardware efficiency while
preserving the full network architecture.

\begin{table*}
\caption{\label{tab:test_students}
Decoding performance of the distilled joint students
at $p=0.004$ on the held-out test sets of
Table~\ref{tab:test}.
Architecture denotes GRU layers $\times$ hidden units.
Quantized models are evaluated using hls4ml C simulation.
W, A, S, and C denote the bit widths of weights,
shared arithmetic, recurrent-state arithmetic,
and accumulators, respectively.
Logical error probabilities $p_L$ are in units of
$10^{-3}$.
Error ratios are reported with paired 99\% confidence
intervals where discordant counts are available.
The final two rows report the $d=9$ joint teacher
(seed 0) evaluated on $2\times10^5$ selection-block
shots per memory basis, separate from the held-out
test results.
}
\begin{ruledtabular}
\begin{tabular}{lllccccccc}
 & & & & \multicolumn{2}{c}{$p_L$ ($10^{-3}$)} & \multicolumn{2}{c}{$p_L$ / MWPM} & \multicolumn{2}{c}{$p_L$ / correlated MWPM} \\
$d$ & Model & Params & Arithmetic & $Z$ & $X$ & $Z$ & $X$ & $Z$ & $X$ \\
\colrule
5 & $1 \times 140$ & 70{,}002 & FP32 & $5.811$ & $6.324$ & $0.783^{+0.016}_{-0.016}$ & $0.736^{+0.015}_{-0.015}$ & $1.04$ & $1.02$ \\
 &  &  & PTQ W16A16 & $5.933$ & $6.395$ & $0.799^{+0.017}_{-0.016}$ & $0.744^{+0.015}_{-0.015}$ & $1.06$ & $1.03$ \\
 &  &  & QAT W8S8C24 & $6.940$ & $7.452$ & $0.935^{+0.019}_{-0.019}$ & $0.867^{+0.017}_{-0.017}$ & $1.24$ & $1.20$ \\
\colrule
7 & $4 \times 100$ & 226{,}102 & FP32 & $4.007$ & $4.683$ & $0.920^{+0.027}_{-0.026}$ & $0.914^{+0.025}_{-0.025}$ & $1.63$ & $1.77$ \\
 &  &  & PTQ W16A16 & $4.141$ & $4.729$ & $0.951^{+0.028}_{-0.027}$ & $0.923^{+0.025}_{-0.025}$ & $1.68$ & $1.79$ \\
 &  &  & QAT W16S16C24 & $3.970$ & $4.682$ & $0.912^{+0.027}_{-0.026}$ & $0.914^{+0.025}_{-0.025}$ & $1.61$ & $1.77$ \\
\colrule
9 & $3 \times 200$ & 650{,}802 & FP32 & $2.966$ & $4.285$ & $1.287^{+0.030}_{-0.029}$ & $1.441^{+0.052}_{-0.050}$ & $3.27^{+0.12}_{-0.11}$ & $3.80^{+0.21}_{-0.20}$ \\
\colrule
\multicolumn{10}{l}{\textit{Selection-block shots, $2 \times 10^5$ per basis (not test shots)}} \\
9 & $4 \times 280$ teacher & 1{,}718{,}362 & FP32 & $1.965$ & $2.440$ & $0.766^{+0.109}_{-0.095}$ & $0.844^{+0.113}_{-0.099}$ & $2.16$ & $1.99$ \\
 &  &  & PTQ W16S16C24 & $1.965$ & $2.435$ & $0.766^{+0.109}_{-0.095}$ & $0.843^{+0.112}_{-0.099}$ & $2.16^{+0.45}_{-0.37}$ & $1.99^{+0.35}_{-0.30}$ \\
\end{tabular}
\end{ruledtabular}
\end{table*}

\subsection{Quantization Results}
\label{sec:quantization_results}

\begin{figure*}[t]
    \centering
    \includegraphics[width=0.85\textwidth]{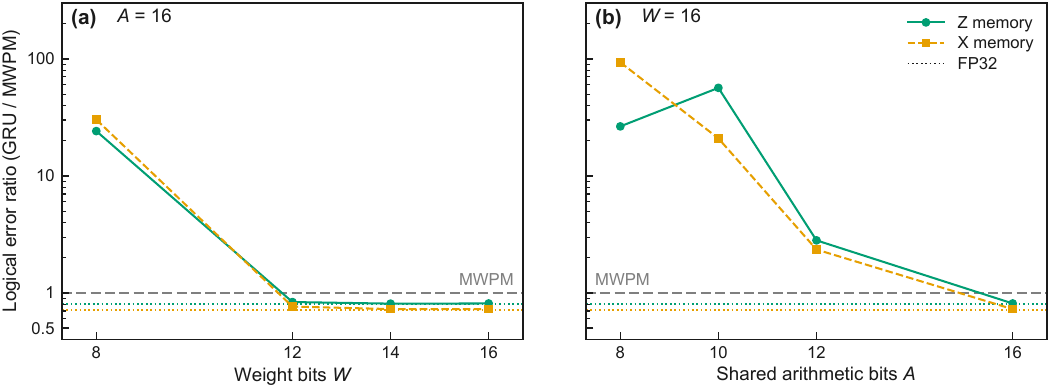}
    \caption{
    Sensitivity of the logical error ratio to
    (a) weight precision $W$ at fixed $A=16$ and
    (b) shared arithmetic precision $A$ at fixed $W=16$
    for the joint $d=5$ GRU student at $p=0.004$.
    Results are obtained from hls4ml C simulation
    on $2\times10^5$ selection-block shots per
    memory basis.
    Ratios are relative to uncorrelated MWPM on
    identical shots.
    The gray dashed line marks MWPM, and horizontal
    dotted lines indicate FP32 performance.
    Connecting lines are guides to the eye.
    }
    \label{fig:ptq_bits}
\end{figure*}

Initial PTQ experiments, together with the profiled
value ranges, indicate that decoding performance
depends not only on the total bit width but also on
the allocation of integer and fractional bits.
Figure~\ref{fig:ptq_bits} illustrates the sensitivity
of decoding performance to weight and shared arithmetic
precision at $d=5$.
While reducing weight precision to 12 bits preserves
an advantage over uncorrelated MWPM, the same reduction
in shared arithmetic precision increases the logical
error ratio to 2.3--2.8, even with 16-bit weights.
At shared arithmetic bit widths of 8 and 10,
the ratios range from 20.9 to 93.3.

\begin{figure*}[t]
    \centering
    \includegraphics[width=0.85\textwidth]{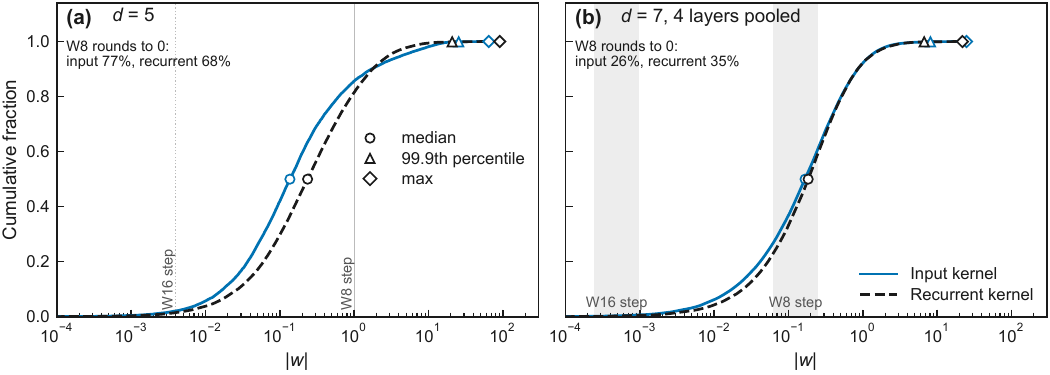}
    \caption{
    Empirical cumulative distributions of absolute
    weight magnitudes for the floating-point joint
    GRU students at (a) $d=5$ and (b) $d=7$.
    The $d=7$ distributions are pooled across four
    recurrent layers.
    Markers indicate the median, 99.9th percentile,
    and maximum absolute weight.
    Vertical lines indicate the quantization step sizes
    for 16-bit (W16) and 8-bit (W8) weight representations
    under maximum-based range allocation, with shaded
    regions representing variation across layers.
    The quantization step size is the spacing between
    adjacent representable weight values.
    Larger step sizes reduce numerical resolution,
    causing weights with magnitudes below half the
    step size to round to zero, as quantified by
    the annotated percentages for W8.
    }
    \label{fig:weight_ecdf}
\end{figure*}

The distributions of learned weights provide insight
into this sensitivity.
Figure~\ref{fig:weight_ecdf} shows the empirical
cumulative distributions of absolute weight magnitudes
for the $d=5$ and $d=7$ students.
Despite its smaller parameter count, the $d=5$ student
exhibits more extreme weight values.
Under maximum-based range allocation, representing
these values in an 8-bit format leaves no fractional
bits, causing approximately 77\% of the input weights
and 68\% of the recurrent weights to round to zero.
This loss of numerical resolution is consistent with
the degradation observed in the 8-bit weight PTQ
experiment.

At $d=7$, the corresponding fractions are 26\% and
35\% when pooled across recurrent layers.
However, the first-layer input kernel alone has
approximately 79\% of its weights rounded to zero.
These differences across models and layers motivate numerical profiling
at both the model and layer levels when selecting
fixed-point formats.

The profiled numerical ranges also reveal substantial
differences in dynamic range between intermediate
computations (Appendix~\ref{app:quantization}).
At $d=5$, the accumulators require nine integer bits,
whereas the recurrent states require only two.
Assigning the same total bit width to both quantities
therefore provides substantially different fractional
resolutions.
These differences motivate mixed-precision arithmetic
with independently specified weight and recurrent-state
precisions and wider accumulators.

At $d=5$, W16A16 PTQ preserves the distilled student's
advantage over MWPM with a small but statistically
significant degradation relative to floating-point
performance (Table~\ref{tab:test_students}).
Combining percentile-based weight-range allocation
with QAT enables further precision reduction to
W8S8C24.
Although this configuration increases the logical
error probability by approximately 18--19\% relative
to the floating-point student, it retains an advantage
over MWPM in both memory bases.

At $d=7$, the combination of QAT and wider
accumulators recovers the performance lost through
uniform 16-bit PTQ, yielding logical error probabilities
comparable to those of the floating-point student.
This illustrates how precision allocation and further
training can jointly mitigate quantization-induced
degradation.

At $d=9$, PTQ of the full joint teacher using
W16S16C24 achieves logical error ratios of 0.766
and 0.843 relative to uncorrelated MWPM in $Z$
and $X$ memory, respectively.
No statistically detectable degradation relative
to floating-point performance is observed on
$2\times10^5$ selection-block shots per memory basis,
disjoint from the calibration samples.

These results motivate retaining the full recurrent
architecture for the subsequent FPGA study at this
distance, with compression achieved through reduced
numerical precision.

\subsection{FPGA Resource Utilization and Latency}
\label{sec:fpga_results}

\begin{figure*}[t]
    \centering
    \includegraphics[width=0.95\textwidth]
    {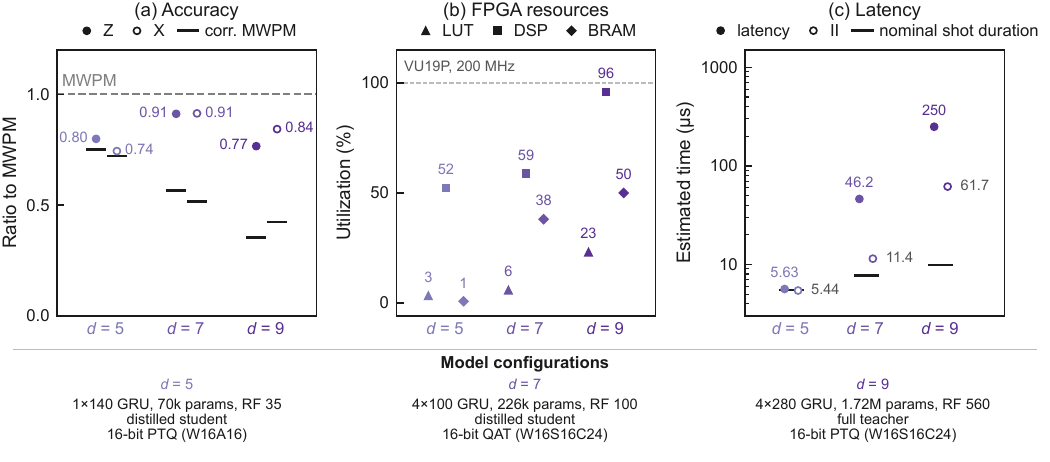}
    \caption{
    (a) Logical error ratios relative to uncorrelated
    MWPM, (b) FPGA resource utilization, and
    (c) estimated worst-case inference latency and
    initiation interval (II) for the fastest
    synthesized VU19P configurations at $p=0.004$.
    Reuse factors are 35, 100, and 560 at $d=5,7,9$,
    respectively.
    Black horizontal lines in (a) indicate correlated
    MWPM performance on identical shots.
    Decoding performance is evaluated on the held-out
    test sets at $d=5,7$ and on $2\times10^5$
    selection-block shots per memory basis at $d=9$.
    Resource utilization is obtained from
    out-of-context logic synthesis targeting the
    VU19P at 200~MHz.
    Timing estimates are obtained from HLS synthesis.
    Black horizontal lines in (c) indicate nominal
    shot durations assuming a syndrome-extraction
    cycle of 1.1~$\mu$s, consistent with the cycle
    duration reported in Ref.~\cite{google2025below}.
    }
    \label{fig:fpga_constraints}
\end{figure*}

Figure~\ref{fig:fpga_constraints} summarizes decoding
performance, FPGA resource utilization, and estimated
inference latency for the fastest synthesized VU19P
configurations at each code distance.
All three quantized decoders retain an advantage over
uncorrelated MWPM in both memory bases.
While correlated MWPM achieves lower logical error
probabilities for these configurations, the present
optimization focuses on uncorrelated MWPM as the
primary benchmark, with correlated MWPM providing
a more stringent target for further optimization.

The distilled students at $d=5$ and $d=7$ require
substantially fewer parameters than their corresponding
teachers, whereas the full teacher architecture is
retained at $d=9$.
Across these configurations, which differ in both
model architecture and reuse factor, DSP utilization
and inference latency increase.
In particular, the fastest synthesized $d=9$ configuration
uses approximately 96\% of the available DSP resources,
leaving limited capacity for further computational
parallelization using DSPs.
The VU19P contains 3{,}840 DSP slices, compared with
12{,}288 on the VU13P. The high DSP utilization therefore
reflects both the computational requirements of the decoder
and the resource capacity of the target device.

Inference latency and initiation interval impose
distinct constraints on real-time decoding.
While latency determines the time required to
produce a decoding decision, the initiation interval
determines the minimum time between successive
input shots.
For the shot-based decoding approach considered here,
an initiation interval no greater than the nominal
shot duration allows the decoder to sustain the
nominal input rate, even if the inference latency
exceeds this duration.

Assuming a syndrome-extraction cycle time of
1.1~$\mu$s~\cite{google2025below}, the nominal
duration of an $r$-round memory experiment is
$1.1r~\mu$s.
At $d=5$, the estimated initiation interval of
5.44~$\mu$s falls within the nominal shot duration
of 5.5~$\mu$s, while the inference latency of
5.64~$\mu$s slightly exceeds it.

At $d=7$ and $d=9$, the initiation intervals
increase to 11.45 and 61.7~$\mu$s, respectively,
with corresponding inference latencies of
46.2 and 249.6~$\mu$s.
Both quantities exceed the corresponding nominal
shot durations.
These results motivate further optimization of
computational parallelism and network architecture.

All 12 synthesized configurations exhibit positive
worst negative slack (WNS), ranging from 0.38 to
1.69~ns at the target clock frequency of 200~MHz.
These timing results are obtained from out-of-context
logic synthesis; post-route timing remains to be
evaluated.
Detailed timing estimates are provided in
Appendix~\ref{app:synth_timing}.

\begin{figure}[t]
    \centering
    \includegraphics[width=0.8\columnwidth]
    {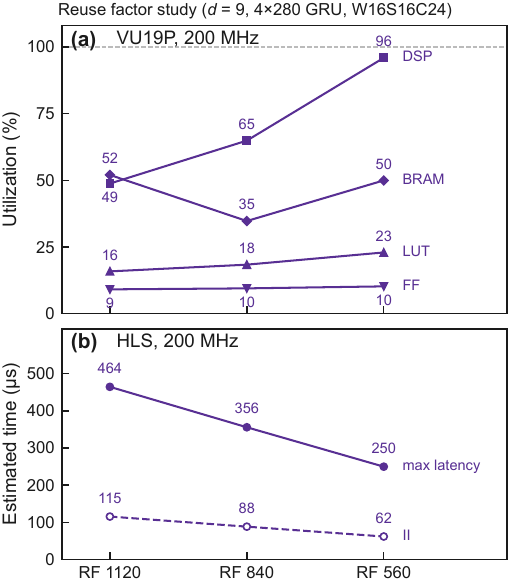}
    \caption{
    Effect of the recurrent-layer reuse factor on
    (a) FPGA resource utilization and (b) estimated
    worst-case inference latency and initiation
    interval for the $d=9$ joint GRU teacher
    quantized using W16S16C24.
    The output dense-layer reuse factor is fixed at 560.
    All configurations target the VU19P at 200~MHz.
    Resources are obtained from out-of-context
    logic synthesis, and timing estimates are
    obtained from HLS synthesis.
    }
    \label{fig:rf_d9}
\end{figure}

We examine the effect of the reuse factor while
keeping the network architecture and numerical
precision fixed (Fig.~\ref{fig:rf_d9}).

At $d=9$, reducing the reuse factor from 1120 to 560
decreases the estimated inference latency by
approximately 46\%, while DSP utilization increases
from 49\% to 96\% and LUT utilization increases
from 16\% to 23\%.
In contrast, FF utilization remains relatively stable,
and BRAM utilization exhibits a nonmonotonic
dependence on the reuse factor.

These results demonstrate that increasing computational
parallelism affects different hardware resources
unequally.
Consequently, reuse-factor selection requires
consideration of multiple resource constraints
rather than a single measure of hardware utilization.

\begin{figure*}[t]
    \centering
    \includegraphics[width=0.95\textwidth]
    {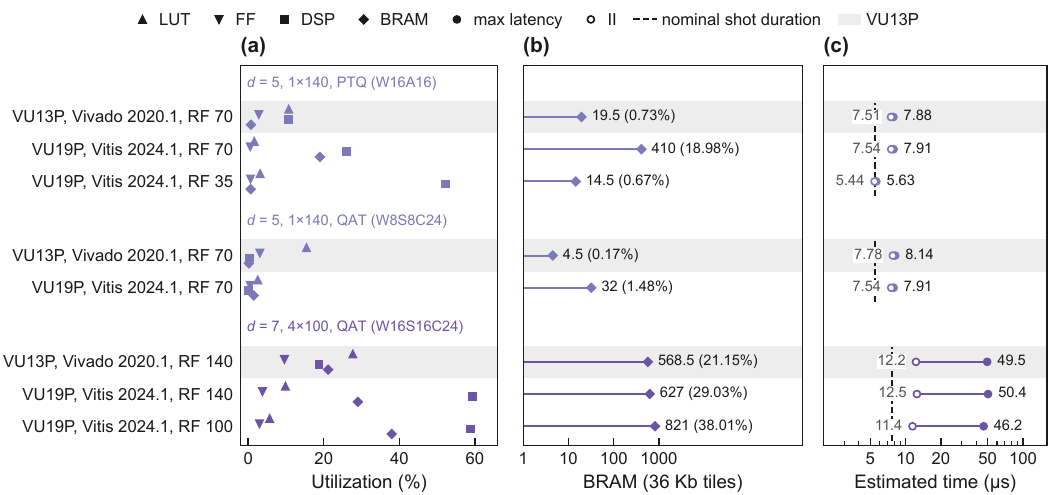}
    \caption{
    Comparison of FPGA synthesis configurations
    for the quantized joint GRU students at $d=5$
    and $d=7$.
    Panels show (a) relative resource utilization,
    (b) absolute BRAM utilization in equivalent
    36-Kb tiles, and (c) estimated worst-case
    inference latency and initiation interval.
    Shaded rows correspond to configurations synthesized
    for the VU13P.
    All designs target 200~MHz.
    Comparisons between shaded and unshaded rows
    at fixed reuse factors involve simultaneous
    changes in the FPGA target and synthesis
    toolchain.
    Dashed vertical lines indicate nominal shot
    durations assuming 1.1~$\mu$s per
    syndrome-extraction round~\cite{google2025below}.
    }
    \label{fig:fpga_toolchain}
\end{figure*}

Numerical precision also influences the distribution
of hardware resource requirements.
At $d=5$, changing from W16A16 to W8S8C24
at a fixed reuse factor of 70 reduces DSP usage
on the VU19P from 1,002 to 6 blocks, while
increasing LUT usage by approximately 60\%,
with an unchanged estimated inference latency
of 1,581 clock cycles (Fig.~\ref{fig:fpga_toolchain}).
A similar redistribution of resources is observed
on the VU13P.
These results illustrate that numerical compression
can shift arithmetic resource requirements from
DSPs toward LUTs without necessarily reducing
inference latency.

Furthermore, resource utilization is sensitive
to the FPGA target and synthesis configuration.
For the $d=5$ W16A16 model at a reuse factor of 70,
absolute BRAM utilization differs by more than
an order of magnitude between the two FPGA
targets, despite comparable estimated inference
latencies.
Because both the FPGA target and synthesis toolchain
change, their individual contributions cannot be
isolated in this comparison.

BRAM utilization also varies with the reuse factor
on the same device and toolchain. For the $d=5$
W16A16 model on the VU19P, BRAM utilization increases
from 14.5 to 410 equivalent 36-Kb tiles as the reuse
factor increases from 35 to 70.
This is consistent with differences in how HLS
partitions and maps arrays to on-chip memory at
different reuse factors.

Taken together, these results highlight the importance
of jointly considering network architecture, numerical
precision, and synthesis configuration in the design
of hardware-efficient neural decoders.
Hardware resource requirements cannot be inferred
solely from model parameter count or numerical
bit width.

\section{Discussion and Conclusions}
\label{sec:conclusion}

In this work, we investigate the interplay between
decoding performance, model capacity, numerical
precision, and hardware efficiency in recurrent
neural decoders for surface-code quantum error
correction.
Joint $X/Z$ GRU decoders outperform uncorrelated
MWPM at all three investigated code distances.
Sharing recurrent layers between memory bases
reduces the total parameter count relative to
separate decoders by approximately 50\% at $d=5,7$
and 31\% at $d=9$, at the cost of higher logical
error probabilities than the single-basis decoders.

Our architecture scaling experiments indicate that
parameter count alone is insufficient to characterize
the decoding capabilities of a recurrent network.
The allocation of parameters between recurrent depth
and hidden width influences decoding performance.
At $d=7$, deeper architectures achieve better decoding
performance than single-layer architectures with
comparable parameter counts.
However, these comparisons reflect finite training
budgets rather than convergence, and the sensitivity
to learning rate at $d=9$ highlights the interaction
between network architecture and training dynamics.

Architectural and numerical compression provide
complementary approaches to hardware-efficient
decoding.
At $d=5$ and $d=7$, model compression factors of
3.68 and 3.31 are achieved while preserving an
advantage over uncorrelated MWPM.
The controlled single-basis experiments indicate
that knowledge distillation can partially compensate
for the performance loss associated with reduced
model capacity, although its effectiveness varies
across architectures.
At $d=9$, where the investigated architectural
compression degrades decoding performance below
that of MWPM, numerical precision reduction
preserves the performance of the full teacher
with no statistically detectable degradation on
the selection block.
The sensitivity to weight distributions and
intermediate numerical ranges motivates precision
allocation based on the numerical characteristics
of different network components.

Previous studies have investigated the trade-offs
between decoding accuracy and hardware
cost~\cite{overwater2022neural}.
Our synthesis results further illustrate that
hardware efficiency depends on the interaction
between network architecture, numerical precision,
computational parallelism, and synthesis configuration.
Numerical precision reduction can redistribute
resource requirements between DSPs and LUTs,
while increasing computational parallelism affects
different hardware resources unequally.
These observations motivate incorporating hardware
resource and timing estimates into the model
optimization process.

Real-time quantum error correction requires both
sufficient decoding throughput and low response
latency~\cite{battistel2023realtime,google2025below}.
At $d=5$, the estimated initiation interval of
5.44~$\mu$s indicates the potential to sustain
the nominal input rate of the shot-based decoding
scheme considered here.
The increasing computational requirements at larger
code distances motivate further investigation of
architectures and hardware implementations that
exploit the temporal structure of syndrome information.

While correlated MWPM achieves lower logical error
probabilities than the quantized decoders at all
three code distances, the present study focuses on
the trade-off between decoding performance and
hardware efficiency rather than maximizing decoding
accuracy alone.
The observed performance gains from architectural
and training optimization and the remaining FPGA
resources in several synthesized configurations
suggest room for further improvement within the
GRU architecture.
Closing the gap with correlated MWPM while meeting
real-time decoding requirements remains an
important direction for future work.

The compression and hardware studies in this work
focus on simulated circuit-level noise at $p=0.004$
with $r=d$ syndrome-extraction rounds per shot.
The shared recurrent layers of the joint decoder are
conditioned on the memory basis throughout each shot.
For more general fault-tolerant circuits, it may be
advantageous to separate syndrome processing from
the selection of logical observables.
Whether explicit basis conditioning of the recurrent
layers is necessary to maintain decoding performance
remains an open question.
Future work could also extend these studies to continuous
syndrome streams and experimentally characterized
noise, and proceed with FPGA place-and-route,
timing closure, and on-hardware validation.

More broadly, this work illustrates the value of
cross-layer optimization in quantum error correction.
Distinguishing constraints imposed by the underlying
physical system from those introduced by algorithmic
and hardware design choices may reveal new
opportunities for scalable quantum computation.
The development of practical quantum error correction
systems therefore benefits from reconsidering the
traditional abstraction boundaries between algorithms,
numerical representations, and hardware execution.

\begin{acknowledgments}
K.K.Y.C. acknowledges the Open Quantum Initiative Undergraduate Fellowship\footnote{\url{https://chicagoquantum.org/oqi-undergraduate-fellowship}}, organized by the Chicago Quantum Exchange, for financial support during a portion of this research.

This work was produced by Fermi Forward Discovery Group, LLC under Contract No. 89243024CSC000002 with the U.S. Department of Energy, Office of Science, Office of High Energy Physics. The United States Government retains and the publisher, by accepting the work for publication, acknowledges that the United States Government retains a non-exclusive, paid-up, irrevocable, world-wide license to publish or reproduce the published form of this work, or allow others to do so, for United States Government purposes. The Department of Energy will provide public access to these results of federally sponsored research in accordance with the DOE Public Access Plan (http://energy.gov/downloads/doe-public-access-plan).

The authors used generative AI tools, Claude Opus 5.5 and Claude Fable 5.2 (Anthropic), to assist with searching the literature, drafting text, preparing figures and tables, checking references against publishers' records, and reviewing, proofreading, and organizing the manuscript.
Each author takes full responsibility for all contents of this paper.
\end{acknowledgments}

\section*{Data Availability}
The data and code that support the findings of this article are available upon reasonable request from the authors.

\bibliography{references}

\appendix
\section{Evaluation Protocol}
\label{app:protocol}

Evaluation pools are generated separately for each code
distance, physical error rate, and memory basis, and
partitioned into disjoint shot ranges
(Table~\ref{tab:partitions}).
Additional separately seeded held-out samples are
generated where specified.
Training seeds are disjoint from all evaluation-pool
seeds.

For the primary joint teacher models, checkpoints are
selected by minimizing the combined logical error count
across both memory bases on the selection block from
epoch 40 onward.
For the primary single-basis models at $p=0.004$,
selection is restricted to the validation-best and
final checkpoints.
Distilled student checkpoints are selected from the
second half of training, while QAT checkpoints are
selected across the fine-tuning period using the
TensorFlow emulator.

The training configurations of the primary single-basis
models at $p=0.004$ are selected by comparing runs on
the evaluation block.
Consequently, evaluation-block results for these models
may be subject to optimistic selection bias.
These configurations inform the joint models,
single-basis $X$ models, and single-basis $Z$ models
at $p=0.003$ and $0.005$.
The architecture and learning-rate studies are
conducted on the evaluation block.

Held-out test blocks are disjoint from the validation,
selection, and evaluation blocks and are reused to
evaluate additional configurations at $p=0.004$.

The comparisons specified in advance comprise the
seed-0 joint decoder at $d=9$ in both memory bases
and the six single-basis $Z$ decoder comparisons
at $p=0.003$ and $0.005$ against uncorrelated MWPM.
Acceptance criteria for the distilled students
and their quantized configurations at $d=5,7$
were also specified before test evaluation.

The held-out test blocks at $p=0.004$ were first
used to evaluate the joint and distilled models.
The single-basis decoders were evaluated on these
blocks subsequently. These comparisons, along with
additional training seeds, correlated MWPM
comparisons, and evaluation-block studies,
are classified as exploratory.

Statistical significance is assessed at a
per-comparison level of $\alpha=0.01$, without
multiple-comparison correction.

Separately, distilled students at $d=5,7$ are evaluated
against the acceptance criteria
$p_L/p_L^{\mathrm{MWPM}}\leq0.97$
and McNemar $P<0.01$ in both memory bases.

For fixed-point range profiling, calibration samples
comprise $5\times10^5$ shots per memory basis from the
selection block (indices $[2.0,2.5)\times10^6$) at
$d=5,7$, and $10^5$ shots per basis from the validation
block (indices $[15.0,15.1)\times10^6$) at $d=9$.

Preliminary PTQ sensitivity experiments at $d=5$
are evaluated on $2\times10^5$ selection-block
shots per memory basis.
The final quantized configurations at $d=5,7$ are
evaluated on the held-out test sets, while the
quantized teacher at $d=9$ is evaluated on
$2\times10^5$ selection-block shots per basis.
All quantization evaluation samples are disjoint
from the calibration samples.
The final $d=7$ hardware configuration is selected
after test evaluation and is therefore exploratory.

Both uncorrelated and correlated MWPM are evaluated
on the same shots as the corresponding neural
decoders.
Detector error models are generated using
\texttt{decompose\_errors=True}, with all other
settings left at their defaults.
Correlated MWPM uses
\texttt{enable\_correlations=True} during both
matching graph construction and decoding.

\begin{table}[t]
    \caption{
    Evaluation data partitions for each code distance,
    physical error rate, and memory basis.
    Blocks consist of disjoint shot ranges within
    a fixed pool, except where separately seeded
    held-out samples are used.
    Index ranges are given in units of $10^6$ shots.
    At $p=0.004$, the $d=5$ $Z$-memory test set is
    generated from a separate seed.
    The $d=9$ $Z$-memory test set contains
    $6\times10^6$ shots, of which $4\times10^6$
    are generated from separate seeds. 
    }
    \label{tab:partitions}
    \centering
    \small
    \setlength{\tabcolsep}{2pt}
    \begin{ruledtabular}
        \begin{tabular}{lccl}
          Block & Range ($10^6$) & Shots/basis & Purpose \\
            \hline
            Validation & $[15.0,15.2)$ & $2\times10^5$ & Monitoring \\
            Selection & $[0,10)$ & $10^7$ & Checkpoint selection \\
            Evaluation & $[15.2,17)$ & $1.8\times10^6$ & Model development \\
            Test & $[17,19)$ & $2\times10^6$ & Final evaluation \\
        \end{tabular}
    \end{ruledtabular}
\end{table}

\section{Control Simulation for the $X/Z$ Memory Asymmetry}
\label{app:xz_h_noise}

Under the standard noise model, uncorrelated MWPM has a higher logical error probability in $X$ memory than in $Z$
memory at the same $d$ and $p$ (Table~\ref{tab:xz_h_noise}). In each syndrome round of our circuit, the
$X$-stabilizer ancillas receive a Hadamard gate before and after their CNOT sequence; the $Z$-stabilizer ancillas
receive none. Every Hadamard layer is followed by a single-qubit depolarizing channel of strength $p$ on the same
qubits. To test whether this noise accounts for the asymmetry, we repeated the simulation with only these channels
removed.

\paragraph{Circuit modification.} Starting from the standard circuit for each memory basis, we deleted the
single-qubit depolarizing instruction that immediately follows each Hadamard layer. We verified on the generated
circuits that every such instruction acts on exactly the qubits of the preceding Hadamard layer, that the Hadamard
gates act only on the $(d^2 - 1)/2$ $X$-stabilizer ancillas, and that all other instructions, including all other
noise channels and their strengths, are unchanged and in the same order. The modification removes $2 \times
(d^2-1)/2 \times d$ channels per circuit (120 at $d = 5$, 336 at $d = 7$, and 720 at $d = 9$) and is the same in $Z$ and $X$ memory.

\paragraph{Simulation conditions.} Both noise models use $p = 0.004$, $d$ syndrome rounds and the rotated surface
code circuit of the main text. For each distance, noise model and memory basis we sampled $10^6$ shots with the
Stim detector sampler (seed 20261205 for every circuit) and decoded them with uncorrelated MWPM (PyMatching 2.4.0)
built from the detector error model of the circuit being decoded, so that the decoder's error model always matches
the noise that generated the shots.

\paragraph{Statistical comparison.} We report $p_L = E/N$ with its binomial standard error, and a 95\% interval on
$p_L^X/p_L^Z$ from treating $E_X$ and $E_Z$ as independent Poisson counts, $\mathrm{SE}[\ln(p_L^X/p_L^Z)] =
(1/E_X + 1/E_Z)^{1/2}$. With the standard noise model the ratio is $1.157$ $[1.121, 1.193]$ at $d = 5$ and $1.182$
$[1.135, 1.230]$ at $d = 7$, which are 9.2 and 8.1 standard errors above 1. Without the post-Hadamard depolarization
the ratio is $0.996$ $[0.965, 1.028]$ at $d = 5$ and $1.000$ $[0.958, 1.044]$ at $d = 7$, both consistent with 1.
The change is confined to $X$ memory: $p_L^X$ falls by 12.2\% at $d = 5$ and 17.7\% at $d = 7$ ($z = -8.3$ and
$-9.4$), while $p_L^Z$ changes by $+2.0\%$ and $-2.8\%$ ($|z| \le 1.3$). The ratio of the two $X/Z$ ratios, modified
over standard, is $0.861$ $[0.823, 0.900]$ at $d = 5$ and $0.847$ $[0.798, 0.898]$ at $d = 7$.
Because every circuit was sampled with the same seed, the $Z$ and $X$ samples are not strictly independent. A
re-run of the same code that kept per-shot outcomes gave a correlation between $Z$ and $X$ failures of at most
0.025, which lowers the variance of $\ln(p_L^X/p_L^Z)$ by about 2\%; the intervals above are therefore slightly
conservative.

Within the resolution of $10^6$ shots per basis, removing the post-Hadamard depolarization on the $X$-stabilizer
ancillas removes the $X/Z$ asymmetry: the modified circuit excludes an $X/Z$ ratio above $1.028$ at $d = 5$ and
above $1.044$ at $d = 7$ at 95\% confidence, against 1.16 and 1.18 with the standard noise model. The same control at $d = 9$ gives $1.341$ $[1.270, 1.417]$ with the standard model and $1.056$ $[0.996, 1.118]$
without the post-Hadamard depolarization; $p_L^X$ falls by 20.9\% ($z = -8.5$) while $p_L^Z$ changes by $+0.6\%$,
and the ratio of the two $X/Z$ ratios is $0.787$ $[0.727, 0.852]$. A residual asymmetry of a few percent cannot be
excluded at $d = 9$.

\begin{table*}
\caption{\label{tab:xz_h_noise}Uncorrelated MWPM logical error probability in $Z$ and $X$ memory for the standard
circuit-level noise model and for the same model with the single-qubit depolarizing channel after the Hadamard gates
on the $X$-stabilizer ancillas removed, at $p = 0.004$ with $d$ rounds. $N$ is the number of shots per memory basis;
$E_Z$ and $E_X$ are the logical errors. $p_L$ is $E/N$ in units of $10^{-3}$ with its binomial standard error. The
interval on $p_L^X/p_L^Z$ is a 95\% interval from independent Poisson counts on the logarithm of the ratio.}
\begin{ruledtabular}
\begin{tabular}{lllrrrccll}
$d$ & $p$ & Noise model & $N$ & $E_Z$ & $E_X$ & $p_L^Z$ & $p_L^X$ & $p_L^X/p_L^Z$ & 95\% interval \\
\colrule
5 & 0.004 & Standard & $1\times10^6$ & 7471 & 8642 & $7.47 \pm 0.09$ & $8.64 \pm 0.09$ & $1.157$ & $[1.121, 1.193]$ \\
 &  & No depolarization after H & $1\times10^6$ & 7618 & 7586 & $7.62 \pm 0.09$ & $7.59 \pm 0.09$ & $0.996$ & $[0.965, 1.028]$ \\
\colrule
7 & 0.004 & Standard & $1\times10^6$ & 4341 & 5129 & $4.34 \pm 0.07$ & $5.13 \pm 0.07$ & $1.182$ & $[1.135, 1.230]$ \\
 &  & No depolarization after H & $1\times10^6$ & 4220 & 4221 & $4.22 \pm 0.06$ & $4.22 \pm 0.06$ & $1.000$ & $[0.958, 1.044]$ \\
\colrule
9 & 0.004 & Standard & $1\times10^6$ & 2220 & 2978 & $2.22 \pm 0.05$ & $2.98 \pm 0.05$ & $1.341$ & $[1.270, 1.417]$ \\
 &  & No depolarization after H & $1\times10^6$ & 2233 & 2357 & $2.23 \pm 0.05$ & $2.36 \pm 0.05$ & $1.056$ & $[0.996, 1.118]$ \\
\end{tabular}
\end{ruledtabular}
\end{table*}

\section{Learning-Rate Sensitivity}
\label{app:lr}

To investigate the interaction between recurrent
architecture and learning-rate selection, we compare
single-basis $Z$-memory GRU decoders at $d=9$ and
$p=0.004$, with recurrent depths $L=1,\ldots,5$
and 280 hidden units per layer.
Two peak learning rates, $\eta=10^{-3}$ and
$\eta=5\times10^{-4}$, are considered.

All configurations use a training budget of 160 epochs
with $10^8$ freshly generated shots per epoch, a batch
size of $10^4$, three warmup epochs, cosine learning-rate
decay to $3\times10^{-5}$, and global gradient-norm
clipping at 0.64.
Paired configurations use the same initialization
seed and training-shot stream, except for the earlier
three-layer configuration at $\eta=5\times10^{-4}$,
which uses a different training-shot stream.
For the nine sweep runs, checkpoints are selected
by minimizing the logical error probability on the
selection block over epoch 20 and all epochs
from 40 to 160.
For the earlier three-layer configuration, only
epochs 148 and 160 are saved, with the latter
selected.

\begin{figure}[t]
    \centering
    \includegraphics[width=\columnwidth]
    {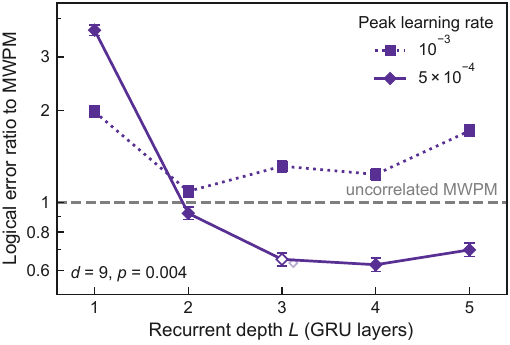}
    \caption{
    Logical error ratios $p_L/p_L^{\mathrm{MWPM}}$ relative
    to uncorrelated MWPM as a function of recurrent depth $L$
    and peak learning rate for single-basis $Z$-memory GRU
    decoders at $d=9$ and $p=0.004$.
    All architectures use 280 hidden units per layer and are
    trained for 160 epochs of $10^8$ freshly generated shots
    per epoch.
    Filled markers represent configurations trained with the
    same initialization seed and shared training-shot stream.
    The darker open diamond at $L=3$ represents an earlier
    run with a different training-shot stream and
    checkpoint-selection procedure.
    The lighter open diamond represents a second training
    seed of that configuration.
    All other configurations use a single training seed.
    Results are evaluated on a common evaluation block
    ($1.8\times10^6$ shots) and reflect performance under
    a fixed training budget rather than at convergence.
    Error bars represent paired 99\% confidence intervals
    for the logical error ratios, accounting for shot-level
    disagreement between GRU and MWPM.
    The dashed horizontal line marks uncorrelated MWPM.
    Connecting lines are guides to the eye.
    }
    \label{fig:lr_depth_d9}
\end{figure}

Figure~\ref{fig:lr_depth_d9} illustrates the sensitivity
of decoding performance to the peak learning rate
across recurrent depths.
At $\eta=10^{-3}$, none of the investigated
architectures outperform MWPM.
Reducing the peak learning rate to
$\eta=5\times10^{-4}$ enables all multilayer
configurations to outperform MWPM, but yields
a higher logical error probability for the
single-layer configuration within the same
training budget.
The best-performing architecture also changes
from two to four recurrent layers.

These results suggest that the observed dependence
of decoding performance on recurrent depth is
conditioned by the training procedure.
Consequently, architecture comparisons using a
common learning rate may not reflect the best
achievable performance of each architecture.
Each configuration is trained with one seed.
The selection-block logical error probability
continues to decrease over the final 20 epochs
in all nine runs of the paired sweep, indicating
incomplete convergence.
For the earlier three-layer configuration,
the final checkpoint is selected, although
the same convergence diagnostic is unavailable.

\begin{table*}
\caption{\label{tab:configs}
Training configurations of the reported GRU model
families at $p=0.004$ unless otherwise specified.
Architecture denotes the number of recurrent layers
and hidden units per layer ($L\times H$).
Shots per epoch and batch sizes are given per memory
basis; joint models train on $10^4$ shots from each
basis per update.
Floating-point training uses Adam with global
gradient-norm clipping at 0.64 and cosine
learning-rate decay to $3\times10^{-5}$.
QAT starts from the pretrained floating-point student
and uses cosine decay to $3\times10^{-7}$.
Test and Eval denote the held-out test and evaluation
blocks, respectively.
Checkpoint-selection criteria and data partitions
are described in Appendix~\ref{app:protocol}.
}
\footnotesize
\renewcommand{\arraystretch}{1.15}
\begin{ruledtabular}
\setlength{\tabcolsep}{1.5pt}
\begin{tabular}{lllrrrcccccl}
Family & Basis & $d$ & Arch. & Params & Epochs & Shots & Batch & Peak LR & Warmup (ep.) & Seeds & Split \\
\colrule
Single-basis & $Z$ & 5 & $1 \times 280$ & 256{,}481 & 80 & $10^8$ & $10^4$ & $3 \times 10^{-3}$ & 0 & 3 & Test \\
 & & 7 & $2 \times 280$ & 747{,}881 & 80 & $10^8$ & $10^4$ & $10^{-3}$ & 3 & 3 & Test \\
 & & 9 & $3 \times 280$ & 1{,}246{,}001 & 240 & $10^8$ & $10^4$ & $5 \times 10^{-4}$ & 3 & 3 & Test \\
\quad $p = 0.003, 0.005$ & $Z$ & 5, 7, 9 & as above & & & & & & & 1 per $p$ & Test \\
\quad $X$ & 5, 7, 9 & as above & & & & & & & 1 & Test \\
\colrule
Joint & $Z$+$X$ & 5 & $1 \times 280$ & 257{,}602 & 80 & $10^8$ & $10^4$ & $3 \times 10^{-3}$ & 0 & 3 & Test \\
 & & 7 & $2 \times 280$ & 749{,}002 & 80 & $10^8$ & $10^4$ & $10^{-3}$ & 3 & 3 & Test \\
 & & 9 & $4 \times 280$ & 1{,}718{,}362 & 240 & $10^8$ & $10^4$ & $5 \times 10^{-4}$ & 3 & 3 & Test \\
\colrule
Distilled joint & $Z$+$X$ & 5 & $1 \times 140$ & 70{,}002 & 160 & $10^8$ & $10^4$ & $3 \times 10^{-3}$ & 0 & 1 & Test \\
student (FP32) & & 7 & $4 \times 100$ & 226{,}102 & 160 & $10^8$ & $10^4$ & $10^{-3}$ & 3 & 1 & Test \\
 & & 9 & $3 \times 200$ & 650{,}802 & 240 & $10^8$ & $10^4$ & $5 \times 10^{-4}$ & 3 & 1 & Test \\
QAT student & $Z$+$X$ & 5, 7 & as FP32 & & 25 & $2 \times 10^7$ & $10^4$ & $3 \times 10^{-5}$ & 0 & 1 & Test \\
\colrule
Distillation pairs & $Z$ & 5 & $1 \times 140$, $1 \times 70$ & 69{,}441; 20{,}021 & 80; 160\footnotemark[1] & $10^8$ & $10^4$ & $3 \times 10^{-3}$ & 0 & 1 per arm & Eval \\
 & & 7 & $2 \times 140$, $2 \times 70$ & 197{,}541; 54{,}671 & 80 & $10^8$ & $10^4$ & $10^{-3}$ & 3 & 1 per arm & Eval \\
\colrule
Depth, 70 units & $Z$ & 7 & $L \times 70$, $L = 1$--10 & 25{,}061--291{,}551 & 80 & $10^8$ & $10^4$ & $10^{-3}$ & 3 & 1 & Eval \\
\quad matched width & $Z$ & 7 & $1 \times 172$, $1 \times 255$ & 114{,}209; 232{,}816 & 80 & $10^8$ & $10^4$ & $10^{-3}$ & 3 & 1 & Eval \\
Depth vs distance & $Z$ & 5 & $L \times 84$, $L = 1$--5 & 27{,}553--197{,}905 & 80 & $10^8$ & $10^4$ & $3 \times 10^{-3}$ & 3 & 1\footnotemark[2] & Eval \\
 & & 7 & $L \times 168$, $L = 1$--5 & 109{,}537--788{,}929 & 80 & $10^8$ & $10^4$ & $10^{-3}$ & 3 & 1\footnotemark[2] & Eval \\
 & & 9 & $L \times 280$, $L = 1$--5 & 303{,}521--2{,}188{,}481 & 160 & $10^8$ & $10^4$ & $5 \times 10^{-4}$\footnotemark[3] & 3 & 1 & Eval \\
\end{tabular}
\end{ruledtabular}
\footnotetext[1]{The $1 \times 70$ pair was also trained for 160 epochs.}
\footnotetext[2]{Second seed at $L = 1$ ($d = 5$) and $L = 1, 2$ ($d = 7$).}
\footnotetext[3]{$10^{-3}$ in the learning-rate appendix. The $L = 3$ point is an earlier run with the same
recipe and a different fresh-shot stream and checkpoint-selection procedure.}
\end{table*}

\section{Numerical Range Profiling}
\label{app:quantization}

Table~\ref{tab:ptq_ranges} summarizes the maximum
absolute numerical values and corresponding
fixed-point bit allocations for the floating-point
joint GRU students at $d=5$ and $d=7$.
Numerical ranges are obtained through layer-wise
profiling using a float64 replay of the models on
the calibration samples described in
Appendix~\ref{app:protocol}.

The recurrent state corresponds to the GRU output
$\mathbf{h}_t$, bounded by $|h_{t,i}|\leq1$,
whereas the accumulator stores intermediate
pre-activation sums.
The integer bit width $I$ is determined using
the maximum-based range-allocation procedure
described in Sec.~\ref{sec:quantization}.
The fractional bit width is $F=16-I$ for
16-bit representations and $F=24-I$ for
the accumulators in C24 configurations.

The tabulated weight allocations correspond to
maximum-based profiling, rather than the
percentile-based allocation used for the
8-bit QAT configuration at $d=5$.
Biases and the output dense layer are also
profiled but are omitted from the table.

\begin{table}
\caption{\label{tab:ptq_ranges}Profiled ranges and integer bits for post-training quantization of the joint $X/Z$ students at $d = 5$ ($1 \times 140$ GRU) and $d = 7$ ($4 \times 100$ GRU). $\max|x|$ is the largest magnitude seen while replaying the FP32 model on $5 \times 10^5$ selection-block shots per basis (indices $[2.0, 2.5) \times 10^6$), separate from the scored shots; for the kernels it is the largest weight. $I$ is the number of integer bits including the sign bit, $I = \max(1, \lfloor \log_2 \max|x| \rfloor + 2)$, and $F = 16 - I$ is the number of fractional bits in the 16-bit fixed-point word. The recurrent state is the GRU output, bounded by 1; $<1$ marks a maximum just below 1, which takes one integer bit fewer than a maximum of exactly 1.}
\small
\begin{ruledtabular}
\begin{tabular}{lllrrr}
$d$ & Quantity & Layer & $\max|x|$ & $I$ & $F$ \\
\colrule
5 & Input kernel & 1 & 64.6 & 8 & 8 \\
 & Recurrent kernel & 1 & 90.8 & 8 & 8 \\
 & Recurrent state & 1 & 1 & 2 & 14 \\
 & Accumulator & 1 & 155 & 9 & 7 \\
\colrule
7 & Input kernel & 1 & 24.8 & 6 & 10 \\
 & Input kernel & 2 & 14.6 & 5 & 11 \\
 & Input kernel & 3 & 12.4 & 5 & 11 \\
 & Input kernel & 4 & 7.2 & 4 & 12 \\
 & Recurrent kernel & 1 & 21.8 & 6 & 10 \\
 & Recurrent kernel & 2 & 19.4 & 6 & 10 \\
 & Recurrent kernel & 3 & 18.4 & 6 & 10 \\
 & Recurrent kernel & 4 & 15.2 & 5 & 11 \\
 & Recurrent state & 1 & $<1$ & 1 & 15 \\
 & Recurrent state & 2 & $<1$ & 1 & 15 \\
 & Recurrent state & 3 & 1 & 2 & 14 \\
 & Recurrent state & 4 & 1 & 2 & 14 \\
 & Accumulator & 1 & 122 & 8 & 8 \\
 & Accumulator & 2 & 62.1 & 7 & 9 \\
 & Accumulator & 3 & 89.3 & 8 & 8 \\
 & Accumulator & 4 & 42.5 & 7 & 9 \\
\end{tabular}
\end{ruledtabular}
\end{table}

\section{Finite-Size Scaling and Threshold Estimation}
\label{app:threshold}

To establish the operating regime of the neural
decoders, we estimate the uncorrelated MWPM threshold
using the circuit-level noise model described in
the main text.
Rotated surface-code $Z$-memory experiments are
simulated at code distances $d=3,5,7,9,11$, with
$r=d$ syndrome-extraction rounds and 12 logarithmically
spaced physical error rates between $p=0.001$
and $p=0.015$.
Sampling continues until approximately $10^3$
logical errors are observed or $10^8$ shots are
generated for each $(d,p)$ configuration.
Simulations use Stim 1.16.0 and Sinter 1.16.0,
with uncorrelated MWPM decoding performed using
PyMatching 2.4.0 and decomposed detector error
models.

Near the threshold, we approximate the finite-size
scaling function using a second-order polynomial,
\begin{equation}
    p_L(p,d) = a + bx + cx^2,
    \qquad
    x = (p-p_{\mathrm{th}})d^{1/\nu},
    \label{eq:threshold_scaling}
\end{equation}
where $p_{\mathrm{th}}$ is the threshold estimate,
$\nu$ is the scaling exponent, and $a$, $b$, and $c$
are fitted coefficients.

The five parameters are determined by nonlinear
weighted least squares, minimizing
\begin{equation}
    \chi^2 =
    \sum_i
    \frac{
        [\hat{p}_{L,i}-p_L(p_i,d_i)]^2
    }{\sigma_i^2},
    \label{eq:threshold_chi2}
\end{equation}
where $\hat{p}_{L,i}$ is the observed logical error
probability and
\begin{equation}
    \sigma_i =
    \sqrt{
        \frac{\hat{p}_{L,i}(1-\hat{p}_{L,i})}{N_i}
    }
\end{equation}
is its estimated binomial standard error for $N_i$
simulated shots.

The fits use the trust-region reflective algorithm
implemented in SciPy's \texttt{least\_squares}~\cite{virtanen2020scipy},
without parameter bounds, and with initial values
\[
    (p_{\mathrm{th}},\nu,a,b,c)
    = (0.0072,1.0,0.03,10,100).
\]
Parameter uncertainties are obtained from the
local covariance approximation,
\begin{equation}
    \mathbf{C} =
    \frac{\chi^2}{N_{\mathrm{dof}}}
    (\mathbf{J}^{\mathsf{T}}\mathbf{J})^{-1},
\end{equation}
where $\mathbf{J}$ is the Jacobian of the weighted
residuals evaluated at the fitted parameters.
The reported parameter uncertainties correspond
to the square roots of the diagonal elements
of $\mathbf{C}$.

The primary fit uses all five code distances and
three physical error rates,
$p\in\{0.005603,0.007167,0.009168\}$.
The resulting estimates are
$p_{\mathrm{th}}=0.007040\pm0.000141$
and $\nu=1.173\pm0.127$,
with $\chi^2/N_{\mathrm{dof}}=65.36/10$.
The relatively large reduced chi-squared indicates
that the quadratic scaling approximation does not
fully capture the observed finite-size behavior.

To assess the sensitivity of the threshold estimate
to the fitting domain, we repeat the analysis over
different contiguous physical error-rate windows
and minimum code distances
(Table~\ref{tab:threshold_windows}).
Only windows containing at least three distinct
physical error rates are included in the reported
variation range, since fits using two error rates
are weakly constrained relative to the number of
free parameters.

\begin{table}[t]
    \caption{
    Sensitivity of the finite-size scaling fit to
    the physical error-rate window and minimum
    code distance $d_{\min}$.
    All fits use a maximum code distance of 11.
    Local fitting uncertainties are multiplied by
    $\sqrt{\chi^2/N_{\mathrm{dof}}}$.
    The primary fit is indicated in bold.
    }
    \label{tab:threshold_windows}
    \centering
    \footnotesize
    \setlength{\tabcolsep}{3pt}
    \begin{ruledtabular}
        \begin{tabular}{ccccc}
            $p$ range (\%) &
            $d_{\min}$ &
            $p_{\mathrm{th}}$ (\%) &
            $\nu$ &
            $\chi^2/N_{\mathrm{dof}}$ \\
            \colrule
            0.438--0.717 & 3 &
            $0.703\pm0.022$ & $1.35\pm0.20$ & 84.94/10 \\
            0.438--0.717 & 5 &
            $0.777\pm0.035$ & $1.64\pm0.24$ & 18.60/7 \\
            \textbf{0.560--0.917} & \textbf{3} &
            $\mathbf{0.704\pm0.014}$ &
            $\mathbf{1.17\pm0.13}$ & \textbf{65.36/10} \\
            0.560--0.917 & 5 &
            $0.746\pm0.009$ & $1.16\pm0.08$ & 8.70/7 \\
            0.438--0.917 & 3 &
            $0.693\pm0.013$ & $1.29\pm0.11$ & 121.30/15 \\
            0.438--0.917 & 5 &
            $0.736\pm0.018$ & $1.36\pm0.13$ & 44.53/11 \\
        \end{tabular}
    \end{ruledtabular}
\end{table}

Excluding $d=3$ systematically increases the
estimated threshold and improves the goodness
of fit across all retained error-rate windows.
For the primary fitting window, the reduced
chi-squared decreases from 6.54 to 1.24 upon
excluding $d=3$.
This behavior is consistent with finite-size
corrections not captured by
Eq.~\eqref{eq:threshold_scaling},
although explicit correction terms are not
investigated here.

The threshold estimates across the six retained
fits span $0.693\%$--$0.777\%$, while the fitted
scaling exponent varies between 1.16 and 1.64.
The threshold range is represented by the shaded
band in the inset of Fig.~\ref{fig:threshold}
and reflects sensitivity to the fitting domain
rather than a statistical confidence interval.
The two simulation points with fewer than 100
logical errors, both at $d=11$, are omitted
from the figure and lie outside all fitting windows.

Since the neural decoder experiments are conducted
at physical error rates between $0.3\%$ and $0.5\%$,
the investigated operating points lie below the
MWPM threshold estimates obtained across these
fitting domains.

\begin{table*}
\caption{\label{tab:synth_timing}Schedule and timing of every synthesized design, target clock 5~ns (200~MHz). II:
initiation interval; II per step: II divided by the $r + 1$ time steps of one shot (6, 8, 10 at $d = 5, 7, 9$), which
assumes one GRU layer processes the steps in sequence; latency: one shot through every layer. Times are cycles
$\times$ 5~ns. HLS: the C-synthesis timing estimate, an estimated clock period (Vivado HLS 2020.1, and Vitis HLS
2024.1 at $d = 9$) or a slack against the 5~ns target less the clock uncertainty (Vitis HLS 2024.1 at $d = 5, 7$).
WNS: worst negative slack of out-of-context Vivado logic synthesis at 5~ns, before placement and routing; $f$: the
clock frequency that WNS implies, $1/(5\,\mathrm{ns} - \mathrm{WNS})$. No design was placed and routed.}
\footnotesize
\begin{ruledtabular}
\begin{tabular}{llllrrccrcccc}
 & & & & & \multicolumn{3}{c}{II} & \multicolumn{2}{c}{Latency} & & & \\
$d$ & Precision & Part & HLS & RF & cycles & $\mu$s & $\mu$s/step & cycles & $\mu$s & HLS timing & WNS (ns) & $f$ (MHz) \\
\colrule
5 & FP32 & VU13P & 2020.1 & 70 & 3{,}401{,}306 & $17006.53$ & $2834.42$ & 3{,}401{,}735 & $17008.7$ & $5.78$ ns est. & $0.38$ & $216$ \\
 & W16A16 & VU13P & 2020.1 & 70 & 1{,}502 & $7.51$ & $1.25$ & 1{,}575 & $7.9$ & $4.33$ ns est. & $0.57$ & $226$ \\
 & W16A16 & VU19P & 2024.1 & 70 & 1{,}508 & $7.54$ & $1.26$ & 1{,}581 & $7.9$ & $+0.00$ ns slack & $1.17$ & $261$ \\
 & W16A16 & VU19P & 2024.1 & 35 & 1{,}088 & $5.44$ & $0.91$ & 1{,}127 & $5.6$ & $-1.62$ ns slack & $0.86$ & $242$ \\
 & W8S8C24 & VU13P & 2020.1 & 70 & 1{,}556 & $7.78$ & $1.30$ & 1{,}629 & $8.1$ & $4.31$ ns est. & $1.29$ & $270$ \\
 & W8S8C24 & VU19P & 2024.1 & 70 & 1{,}508 & $7.54$ & $1.26$ & 1{,}581 & $7.9$ & $+0.01$ ns slack & $1.55$ & $290$ \\
\colrule
7 & W16S16C24 & VU13P & 2020.1 & 140 & 2{,}450 & $12.25$ & $1.53$ & 9{,}903 & $49.5$ & $4.38$ ns est. & $1.22$ & $264$ \\
 & W16S16C24 & VU19P & 2024.1 & 140 & 2{,}498 & $12.49$ & $1.56$ & 10{,}071 & $50.4$ & $-0.07$ ns slack & $1.69$ & $302$ \\
 & W16S16C24 & VU19P & 2024.1 & 100 & 2{,}290 & $11.45$ & $1.43$ & 9{,}239 & $46.2$ & $-0.07$ ns slack & $1.43$ & $280$ \\
\colrule
9 & W16S16C24 & VU19P & 2024.1 & 1120 & 23{,}082 & $115.41$ & $11.54$ & 92{,}881 & $464.4$ & $3.72$ ns est. & $1.59$ & $293$ \\
 & W16S16C24 & VU19P & 2024.1 & 840 & 17{,}642 & $88.21$ & $8.82$ & 71{,}121 & $355.6$ & $3.72$ ns est. & $1.59$ & $293$ \\
 & W16S16C24 & VU19P & 2024.1 & 560 & 12{,}342 & $61.71$ & $6.17$ & 49{,}921 & $249.6$ & $3.72$ ns est. & $1.59$ & $293$ \\
\end{tabular}
\end{ruledtabular}
\end{table*}

\section{FPGA Synthesis Timing}
Table~\ref{tab:synth_timing} lists the schedule and timing of every synthesized design. Initiation interval and
latency are the worst-case values from the HLS synthesis reports, converted to time with the 5~ns target clock
period. The HLS timing column gives the C-synthesis estimate: an estimated clock period for Vivado HLS 2020.1 and for
the $d = 9$ Vitis HLS 2024.1 builds, and a slack against the target for the $d = 5, 7$ Vitis HLS 2024.1 builds. For
the fastest $d = 5$ design, HLS reports a slack of $-1.62$~ns, while out-of-context Vivado logic synthesis meets the
target with a WNS of $+0.86$~ns. All 12 designs have positive WNS (0.38--1.69~ns). No design was placed and routed,
so post-route timing is not available.

Each GRU layer is a single pipeline stage that processes the $r + 1$ time steps of a shot in sequence, so the
initiation interval is set by the slowest layer and the latency by the sum over layers. The synthesis reports for
$d = 5$ and 7 list this loop directly, giving 0.91 and 1.43~$\mu$s per step for the fastest designs; at $d = 9$ the
loop is not listed in the top-level report and the per-step time of 6.17~$\mu$s is inferred from the initiation
interval.
\label{app:synth_timing}

\end{document}